\documentclass[superscriptaddress, amsmath,amssymb, aps,twocolumn,longbibliography]{revtex4-2}
\usepackage{graphicx}%
\usepackage{dcolumn}%
\usepackage{amsthm}
\usepackage{bm}%
\newcommand{\ket}[1]{|#1\rangle}

\pdfoutput=1
\usepackage{graphicx,graphics,epsfig,subfigure,times,bm,bbm,amssymb,amsmath,amsthm,mathrsfs,MnSymbol}
\usepackage{gensymb}
\usepackage{amsfonts}
\usepackage[pdfstartview=FitH]{hyperref}
\hypersetup{
    colorlinks=true,       %
    linkcolor=red,          %
    citecolor=magenta,        %
    filecolor=magenta,      %
    urlcolor=cyan,           %
    runcolor=cyan}

\usepackage{epstopdf}
\usepackage[pdftex]{color}
\usepackage{braket}%
\usepackage{enumerate}
\usepackage[normalem]{ulem}
\usepackage[usenames,dvipsnames]{xcolor}
\usepackage{multirow}
\usepackage{mathtools}

\definecolor{orange}{rgb}{1,0.5,0}

\newcommand{\ignore}[1]{}
\usepackage{geometry}

\begin{document}

\title{Constrained False-Vacuum Dynamics in a Superconducting Lattice Gauge Simulator}
\affiliation{Beijing Key Laboratory of Fault-Tolerant Quantum Computing, Beijing Academy of Quantum Information Sciences, Beijing 100193, China}
\author{Hao-Tian Liu}
	\thanks{These authors contributed equally to this work.}
    \affiliation{Beijing National Laboratory for Condensed Matter Physics, Institute of Physics, Chinese Academy of Sciences, Beijing 100190, China}
	\affiliation{School of Physical Sciences, University of Chinese Academy of Sciences, Beijing 100049, China}
	
\author{Yong-Yi Wang}
	\thanks{These authors contributed equally to this work.}
    \affiliation{Beijing Key Laboratory of Fault-Tolerant Quantum Computing, Beijing Academy of Quantum Information Sciences, Beijing 100193, China}

\author{Chu-Hong Yang}
    \thanks{These authors contributed equally to this work.}
    \affiliation{Beijing Key Laboratory of Fault-Tolerant Quantum Computing, Beijing Academy of Quantum Information Sciences, Beijing 100193, China}

\author{Yun-Hao Shi}
    \affiliation{School of Physics, Xi’an Jiaotong University, Xi’an 710049, China}

\author{Kui Zhao}
    \affiliation{Beijing Key Laboratory of Fault-Tolerant Quantum Computing, Beijing Academy of Quantum Information Sciences, Beijing 100193, China}

\author{Mei-Ling Li}
    \affiliation{Beijing Key Laboratory of Fault-Tolerant Quantum Computing, Beijing Academy of Quantum Information Sciences, Beijing 100193, China}

\author{Tian-Ming Li}
    \affiliation{PsiSpectra Sci-Tech Co., Beijing 100190, China}  

\author{Ziting Wang}
    \affiliation{Center for Joint Quantum Studies, Department of Physics, School of Science, Tianjin University, Tianjin 300072, China}

\author{Cai-Ping Fang}
    \affiliation{Beijing National Laboratory for Condensed Matter Physics, Institute of Physics, Chinese Academy of Sciences, Beijing 100190, China}
	\affiliation{School of Physical Sciences, University of Chinese Academy of Sciences, Beijing 100049, China}	

\author{Zheng-He Liu}
    \affiliation{Beijing National Laboratory for Condensed Matter Physics, Institute of Physics, Chinese Academy of Sciences, Beijing 100190, China}
	\affiliation{School of Physical Sciences, University of Chinese Academy of Sciences, Beijing 100049, China}		

\author{Wei-Ping Yuan}
    \affiliation{Beijing National Laboratory for Condensed Matter Physics, Institute of Physics, Chinese Academy of Sciences, Beijing 100190, China}
	\affiliation{School of Physical Sciences, University of Chinese Academy of Sciences, Beijing 100049, China}

\author{Qing-Yuan Wu}
    \affiliation{Beijing National Laboratory for Condensed Matter Physics, Institute of Physics, Chinese Academy of Sciences, Beijing 100190, China}
	\affiliation{School of Physical Sciences, University of Chinese Academy of Sciences, Beijing 100049, China}	

\author{Jia-Cheng Song}
\affiliation{Beijing National Laboratory for Condensed Matter Physics, Institute of Physics, Chinese Academy of Sciences, Beijing 100190, China}
\affiliation{School of Physical Sciences, University of Chinese Academy of Sciences, Beijing 100049, China}

\author{Yu Liu}
    \affiliation{Beijing National Laboratory for Condensed Matter Physics, Institute of Physics, Chinese Academy of Sciences, Beijing 100190, China}

\author{Gui-Han Liang}
\affiliation{Beijing National Laboratory for Condensed Matter Physics, Institute of Physics, Chinese Academy of Sciences, Beijing 100190, China}
\affiliation{School of Physical Sciences, University of Chinese Academy of Sciences, Beijing 100049, China}

\author{Cheng-Lin Deng}
\affiliation{Beijing Key Laboratory of Fault-Tolerant Quantum Computing, Beijing Academy of Quantum Information Sciences, Beijing 100193, China}
    \affiliation{PsiSpectra Sci-Tech Co., Beijing 100190, China}

\author{Yi-Han Yu}
\affiliation{Beijing National Laboratory for Condensed Matter Physics, Institute of Physics, Chinese Academy of Sciences, Beijing 100190, China}
\affiliation{School of Physical Sciences, University of Chinese Academy of Sciences, Beijing 100049, China}

\author{Zhen-Ting Bao}
\affiliation{Beijing National Laboratory for Condensed Matter Physics, Institute of Physics, Chinese Academy of Sciences, Beijing 100190, China}
\affiliation{School of Physical Sciences, University of Chinese Academy of Sciences, Beijing 100049, China}

\author{Xu-Yang Gu}
\affiliation{Beijing National Laboratory for Condensed Matter Physics, Institute of Physics, Chinese Academy of Sciences, Beijing 100190, China}
\affiliation{School of Physical Sciences, University of Chinese Academy of Sciences, Beijing 100049, China}

\author{Yong-Xi Xiao}
\affiliation{Beijing National Laboratory for Condensed Matter Physics, Institute of Physics, Chinese Academy of Sciences, Beijing 100190, China}
\affiliation{School of Physical Sciences, University of Chinese Academy of Sciences, Beijing 100049, China}

\author{Da'er Feng}
\affiliation{Beijing National Laboratory for Condensed Matter Physics, Institute of Physics, Chinese Academy of Sciences, Beijing 100190, China}
\affiliation{School of Physical Sciences, University of Chinese Academy of Sciences, Beijing 100049, China}

\author{Min-Xuan Zhou}
\affiliation{Beijing National Laboratory for Condensed Matter Physics, Institute of Physics, Chinese Academy of Sciences, Beijing 100190, China}
\affiliation{School of Physical Sciences, University of Chinese Academy of Sciences, Beijing 100049, China}

\author{Shuai-Li Wang}
\affiliation{Beijing National Laboratory for Condensed Matter Physics, Institute of Physics, Chinese Academy of Sciences, Beijing 100190, China}
\affiliation{School of Physical Sciences, University of Chinese Academy of Sciences, Beijing 100049, China}

\author{Jun-Jie Zhao}
\affiliation{Beijing National Laboratory for Condensed Matter Physics, Institute of Physics, Chinese Academy of Sciences, Beijing 100190, China}
\affiliation{School of Physical Sciences, University of Chinese Academy of Sciences, Beijing 100049, China}

\author{Wen-Da Tang}
\affiliation{Beijing National Laboratory for Condensed Matter Physics, Institute of Physics, Chinese Academy of Sciences, Beijing 100190, China}
\affiliation{School of Physical Sciences, University of Chinese Academy of Sciences, Beijing 100049, China}

\author{Zhongcheng Xiang}
    \affiliation{Beijing National Laboratory for Condensed Matter Physics, Institute of Physics, Chinese Academy of Sciences, Beijing 100190, China}

\author{Xiaohui Song}
    \affiliation{Beijing National Laboratory for Condensed Matter Physics, Institute of Physics, Chinese Academy of Sciences, Beijing 100190, China}    

\author{Dongning Zheng}
    \affiliation{Beijing National Laboratory for Condensed Matter Physics, Institute of Physics, Chinese Academy of Sciences, Beijing 100190, China}

\author{Zheng-An Wang}
\affiliation{Beijing Key Laboratory of Fault-Tolerant Quantum Computing, Beijing Academy of Quantum Information Sciences, Beijing 100193, China}

\author{Guangming Xue}
    \affiliation{Beijing Key Laboratory of Fault-Tolerant Quantum Computing, Beijing Academy of Quantum Information Sciences, Beijing 100193, China}

\author{Kaixuan Huang}
    \thanks{huangkx@baqis.ac.cn}
    \affiliation{Beijing Key Laboratory of Fault-Tolerant Quantum Computing, Beijing Academy of Quantum Information Sciences, Beijing 100193, China}

\author{Haifeng Yu}
    \thanks{hfyu@baqis.ac.cn}
    \affiliation{Beijing Key Laboratory of Fault-Tolerant Quantum Computing, Beijing Academy of Quantum Information Sciences, Beijing 100193, China}
    \affiliation{Hefei National Laboratory, Hefei 230088, China}

\author{Kai Xu}
    \thanks{kaixu@iphy.ac.cn}
    \affiliation{Beijing National Laboratory for Condensed Matter Physics, Institute of Physics, Chinese Academy of Sciences, Beijing 100190, China}
    \affiliation{School of Physical Sciences, University of Chinese Academy of Sciences, Beijing 100049, China}
    \affiliation{Beijing Key Laboratory of Fault-Tolerant Quantum Computing, Beijing Academy of Quantum Information Sciences, Beijing 100193, China}
    \affiliation{Hefei National Laboratory, Hefei 230088, China}
    \affiliation{Beijing Key Laboratory of Advanced Quantum Technology, Beijing 100190, China}
    
\author{Heng Fan}
    \thanks{hfan@iphy.ac.cn}
    \affiliation{Beijing National Laboratory for Condensed Matter Physics, Institute of Physics, Chinese Academy of Sciences, Beijing 100190, China}
    \affiliation{School of Physical Sciences, University of Chinese Academy of Sciences, Beijing 100049, China}
    \affiliation{Beijing Key Laboratory of Fault-Tolerant Quantum Computing, Beijing Academy of Quantum Information Sciences, Beijing 100193, China}
    \affiliation{Hefei National Laboratory, Hefei 230088, China}
   \affiliation{Beijing Key Laboratory of Advanced Quantum Technology, Beijing 100190, China}
    
\begin{abstract}
    False-vacuum decay, which typically proceeds through the nucleation of true-vacuum bubbles, is a fundamental phenomenon in quantum physics. 
    In lattice gauge theories, gauge constraints and local resonance conditions can strongly shape false-vacuum dynamics. However, their interplay remains largely unexplored experimentally.
    Here we study these dynamics through quenches from a false-vacuum product state in a spin-$1/2$ $U(1)$ quantum link model, encoded in a Bose--Hubbard chain of up to 35 multi-level
    superconducting transmons. 
    By tuning the matter mass and electric-field coupling, we access weakly detuned, strongly detuned, and selectively resonant regimes.
    At the local pair-creation resonance, the system repeatedly reaches configurations with large gauge-link Hamming distances from the initial false vacuum, while the response to a central defect remains localized, in contrast to its extended propagation in the deconfined regime.
    Electric-field scans further reveal the selective enhancement of one- and three-link flux bubbles at distinct field values, demonstrating resonance-based control over bubble sizes. 
    Our results establish a superconducting platform for exploring constrained non-equilibrium and false-vacuum dynamics in lattice gauge theories.
\end{abstract}
\pacs{Valid PACS appear here}

\maketitle

\begin{figure*}[htbp]
\includegraphics[width=1\linewidth]{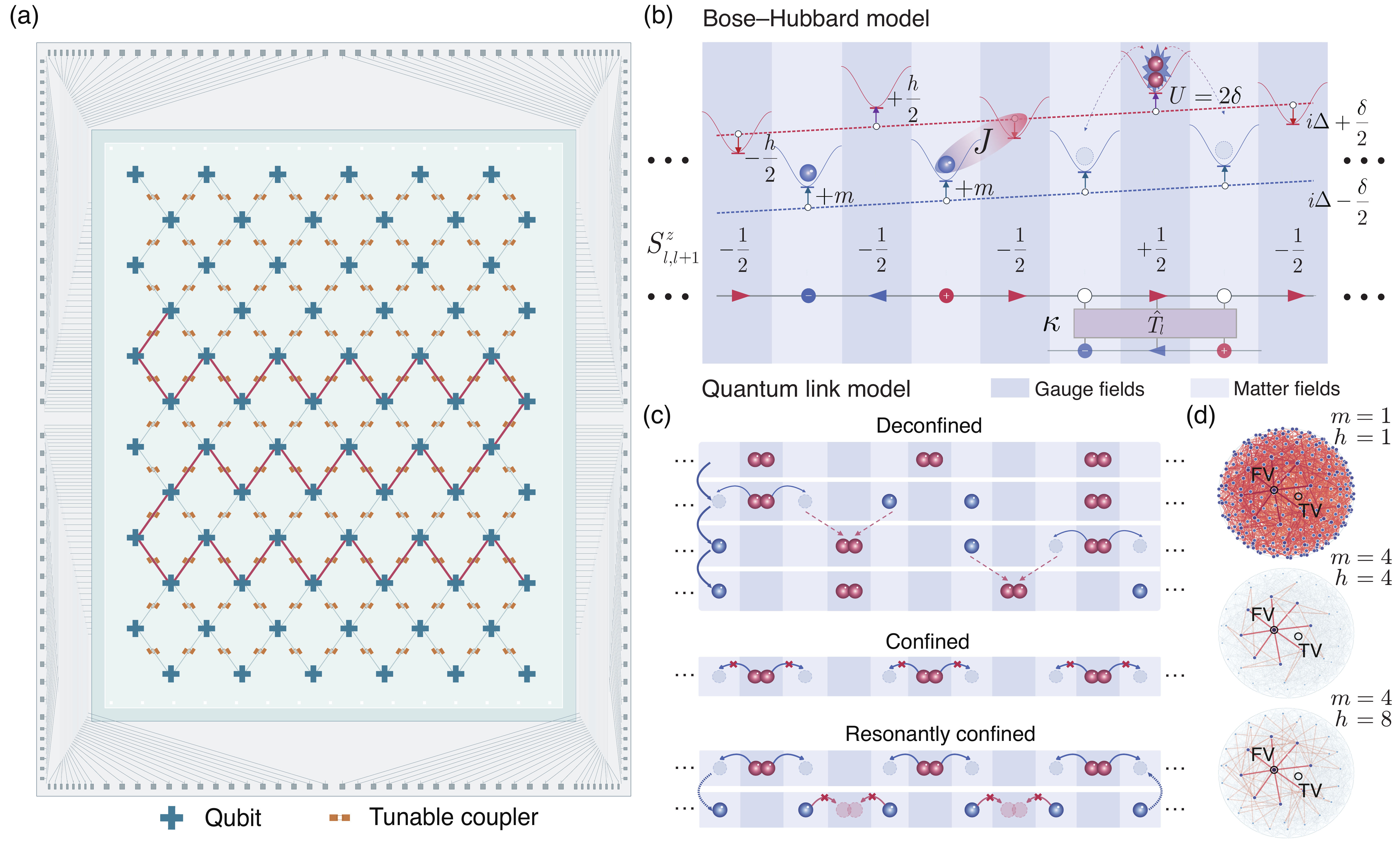}\\
\caption{Superconducting implementation of the $U(1)$ QLM and its dynamical regimes. 
(a) Schematic of the superconducting processor comprising a $6 \times 12$ array of transmon qubits connected by tunable couplers. The $N=35$ qubits used in the experiment are indicated by red lines. 
(b) Mapping from the BH chain to the spin-$1/2$ QLM. The resonant three-site conversion
$020\leftrightarrow101$, enabled by the onsite frequency $\omega_i^{(0)}=(-1)^i\delta/2+i\Delta$ with $\delta=U/2$, generates the effective matter--gauge coupling. An additional period-four onsite potential $W_i=[m,h/2,m,-h/2,\ldots]$ controls the matter mass $m$ and electric-field coupling $h$. 
(c) Schematic illustrations of the three regimes: deconfined (extensive bubble growth), confined (suppressed bubble nucleation), and resonantly confined (resonant pair creation within confined blocks). 
(d) Representative configuration-space graphs for the three regimes at $(m,h)=(1,1)$, $(4,4)$, and $(4,8)~\mathrm{MHz}$, respectively. The 4,181 configurations are grouped into $2^8$ vertices according to the spin configurations of the eight even gauge links. Vertex and edge colors represent time-averaged group probabilities and cumulative probability flows over $400$--$800$ ns, respectively. FV (TV) marks the groups containing the false (true) vacuum. }
\label{fig:overview}
\end{figure*}

\begin{figure}[htbp]
\includegraphics[width=1\linewidth]{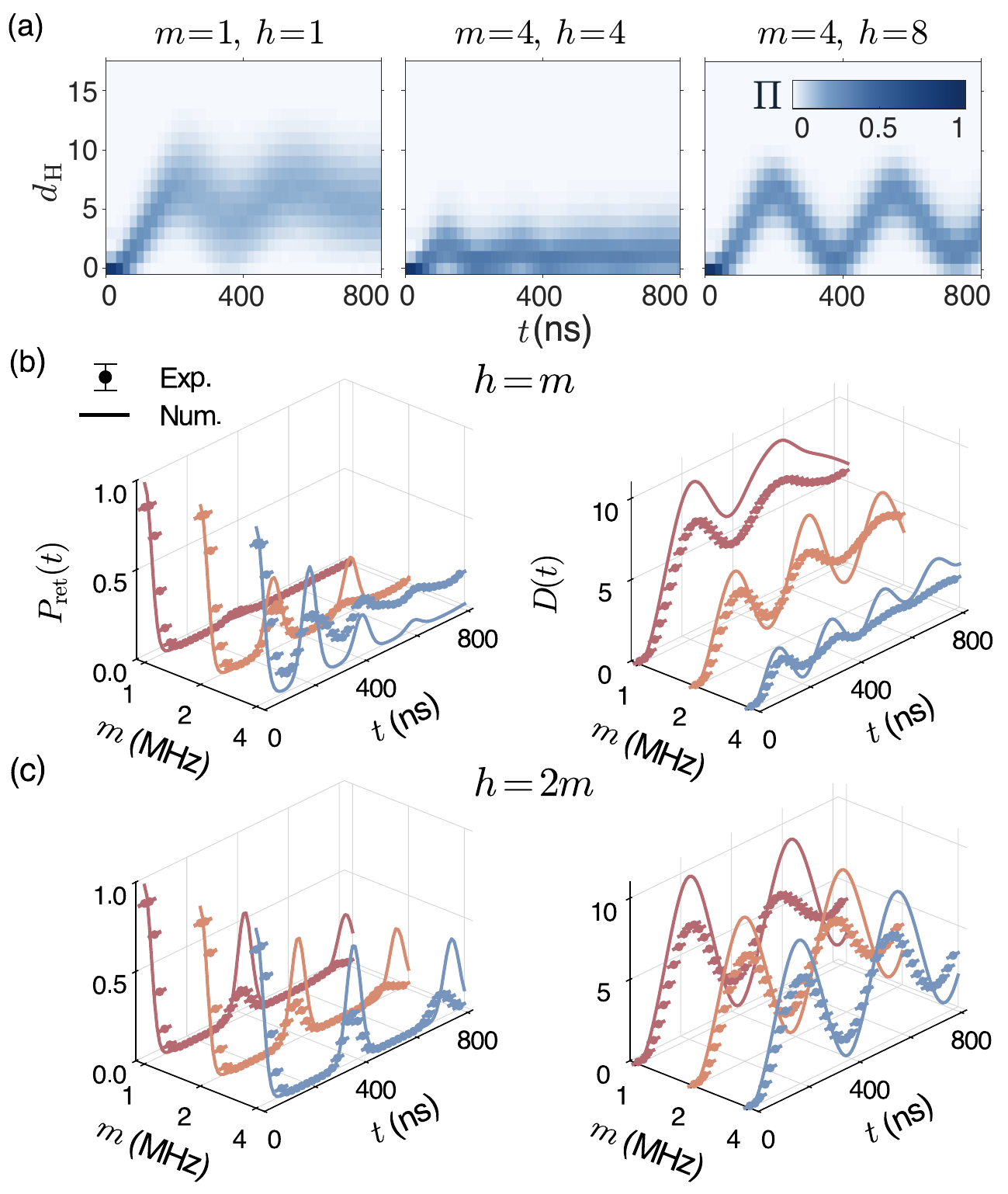}\\
\caption{False-vacuum dynamics in configuration space. (a) Experimentally measured Hamming-shell distributions as a function of time, resolved by the Hamming distance  $d_{\mathrm{H}}$ from the initial false-vacuum configuration at $(m,h)=(1,1)$, $(4,4)$, and $(4,8)~\mathrm{MHz}$, respectively. (b,c) Return probability $P_{\rm ret}(t)$ and mean
Hamming distance $D(t)$ along the parameter paths (b) $h=m$  and (c) $h=2m$. Circles denote experimental results with $1\sigma$ error bars from bootstrap resampling, and curves denote numerical simulations of the BH model including decoherence.}
\label{fig:paths}
\end{figure}

\begin{figure*}[htbp]
\includegraphics[width=1\linewidth]{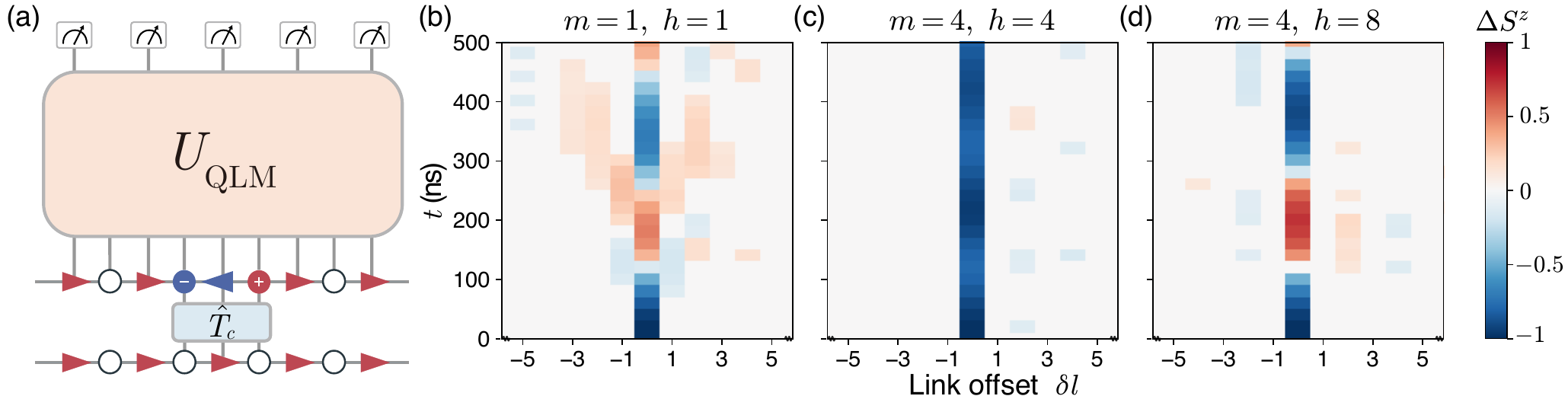}\\
\caption{Spatially resolved response to a local perturbation. (a) Schematic of the local perturbation, created by converting the central three-site unit from $020$ to $101$. (b--d) Measured spatiotemporal response $\Delta S^z_{\delta l}(t)$ in the (b) deconfined $(m,h)=(1,1)$, (c) confined $(m,h)=(4,4)$, and (d) resonantly confined $(m,h)=(4,8)$ regimes. Only the eleven bulk links around the central perturbation are shown for visual clarity.}
\label{fig:response}
\end{figure*}

\noindent
A metastable false vacuum can decay via quantum tunneling, typically through the nucleation of bubbles of the lower-energy vacuum~\cite{coleman1977,callan1977}. Its nonperturbative nature makes decay rates and the real-time dynamics challenging to characterize. Quantum simulators offer controllable platforms for investigating these processes~\cite{feynman1982,martinez2016,klco2018,billam2019,abel2021,ng2021,jenkins2024prd}. Recent experiments have demonstrated bubble nucleation in atomic superfluids~\cite{zenesini2024}, quantized bubble dynamics and interactions on a superconducting quantum annealer~\cite{vodeb2025}, and false-vacuum decay and resonant bubble nucleation in Rydberg atom arrays~\cite{chao2026}.

In gauge theories, an external electric field can induce false-vacuum decay via Schwinger pair production~\cite{schwinger1951}. In lattice gauge theories (LGTs), Gauss's law constrains pair-creation processes and the accessible many-body configurations~\cite{wilson1974,kogut1975}. Quantum link models (QLMs) retain exact local gauge invariance with finite-dimensional gauge fields~\cite{horn1981,chandrasekharan1997}, providing a promising route for quantum simulation of LGTs~\cite{banerjee2012,wiese2013,zohar2016,halimeh2025}. 
Cold-atom and Rydberg simulators have enabled experimental studies of $U(1)$ LGTs and their associated many-body phenomena~\cite{mil2020,yang2020,zhou2022,zhang2025,xiang2025,gonzalezcuadra2025,karch2026}.
More recently, field-dependent pair production from a false vacuum has been probed in a $U(1)$ QLM using a cold-atom simulator~\cite{zhu2026}.
Superconducting circuits provide an alternative platform for simulating dynamical gauge fields~\cite{marcos2013,marcos2014}, and a minimal three-site $U(1)$ QLM has been experimentally demonstrated~\cite{busnaina2025}.

Local gauge constraints in LGTs can shape the connectivity of many-body configuration space. In one-dimensional spin-$1/2$ $U(1)$ QLMs, Gauss's law manifests as PXP-type kinetic constraints~\cite{surace2020}, with connections to nonergodic dynamics involving many-body scarring and Hilbert-space fragmentation~\cite{sala2020,moudgalya2022review,desaules2023a,desaules2024}. 
Experimental signatures of such constrained dynamics have been observed across various quantum simulation platforms~\cite{bluvstein2021,kohlert2023,adler2024,zhao2025,wang2025,datla2026}.
However, the interplay between Gauss-law constraints and local resonances in shaping configuration-space exploration and the resulting false-vacuum dynamics remains unexplored experimentally.

Here we investigate constrained false-vacuum dynamics in a superconducting Bose--Hubbard (BH) chain of up to $N=35$ transmons, which realizes a spin-$1/2$ $U(1)$ QLM. The experimental challenge lies in precisely controlling these multi-level transmons beyond the hard-core boson limit. 
By tuning the matter mass and electric-field coupling, we access deconfined, confined, and resonantly confined regimes. Starting from false-vacuum product states in experiments, we characterize configuration-space exploration, probe the real-space response to local perturbations, and resolve electric-flux bubbles of different lengths. These results reveal that local resonances shape false-vacuum dynamics by enhancing configuration-space exploration and selectively favoring flux bubbles of different lengths, without necessarily inducing extended real-space propagation of local perturbations.\\

\noindent
\textbf{\large{Model and setup}}\\
Our target model is a spin-$1/2$ $U(1)$ QLM in $(1+1)$ dimensions, described by the Hamiltonian
\begin{equation}
\begin{aligned}
\hat H_{\rm QLM}={}&-\kappa\sum_{l=1}^{L-1}
(\hat\psi_l\hat S^+_{l,l+1}\hat\psi_{l+1}
+\mathrm{h.c.})\\
&+m\sum_{l=1}^{L}\hat\psi_l^\dagger\hat\psi_l
+h\sum_{l=1}^{L-1}(-1)^{l+1}\hat S^z_{l,l+1},
\end{aligned}
\label{eq:QLM}
\end{equation}
where $\hat\psi_l$ denotes the staggered fermionic matter field, representing particles and antiparticles on alternating sites, and $\hat S_{l,l+1}$ represents the spin-$1/2$ gauge field on the intervening link. The electric field is defined as $\hat E_{l,l+1}=(-1)^{l+1}\hat S^z_{l,l+1}$. The local conversion operator $\hat T_l=\hat\psi_l\hat S^+_{l,l+1}\hat\psi_{l+1} +\mathrm{h.c.}$ creates or annihilates particle--antiparticle pairs accompanied by a reversal of the intervening electric flux, while preserving Gauss's law. Here, $\kappa$, $m$, and $h$ denote the matter--gauge coupling, matter mass, and electric-field coupling, respectively. Throughout this work, we set the Planck constant $h_P=1$ and express energies in frequency units (MHz).

We realize this QLM using an array of up to $N=2L-1=35$ superconducting transmon qubits, however with an additional two-photon energy level, as shown in Fig.~\ref{fig:overview}(a). The array is effectively described by a one-dimensional BH model~\cite{hacohengourgy2015,roushan2017}, with the odd and even BH sites encoding the $L$ matter fields and $L-1$ gauge links, respectively. The matter fields are encoded in the transmon levels $\ket{0}$ and $\ket{1}$, while the gauge fields are encoded in $\ket{0}$ and $\ket{2}$~\cite{yang2020}. By engineering the qubit frequencies and nearest-neighbor couplings, we realize the resonant three-site conversion $\ket{\cdots020\cdots}\leftrightarrow \ket{\cdots101\cdots}$ through second-order tunneling, which generates the effective matter--gauge interaction with $\kappa\simeq 1.36$ MHz. A programmable period-four onsite potential is then superimposed onto the calibrated frequencies to independently control the matter mass $m$ and electric-field coupling $h$, as illustrated in Fig.~\ref{fig:overview}(b). Details of the mapping and experimental calibration are provided in Methods and Supplementary Information.

The electric-field coupling $h$ explicitly breaks the bulk $Z_2$ translation symmetry, lifting the degeneracy between the two opposite uniform electric-flux configurations. For $h>0$, the uniform positive- (negative-) flux configurations correspond to the false (true) vacuum in the bulk. We impose open boundary conditions with fixed boundary fields $E_{0,1}=E_{L,L+1}=+1/2$ and restrict our study to the physical sector satisfying Gauss's law. We initialize the system in the false-vacuum state, $\ket{\mathrm{FV}}_{\mathrm{QLM}}
=\ket{\emptyset,\triangleright,\emptyset,
\triangleright,\ldots,\triangleright,\emptyset}$,
where $\emptyset$ denotes an unoccupied matter site and $\triangleright$ denotes a gauge link with electric flux $E_{l,l+1}=+1/2$. This state corresponds to the BH product state $|\mathrm{FV}\rangle_{\mathrm{BH}} =|02000200\cdots20\rangle$.\\

\noindent
\textbf{\large{Configuration-space dynamics}}\\
Within the physical sector, energy mismatches associated with local matter--gauge conversions can further restrict the effective connectivity between Gauss-law-allowed configurations, leading to nonergodic dynamics~\cite{desaules2024}. Consequently, false-vacuum dynamics is governed not only by the energetics of true-vacuum bubble nucleation, but also by the dynamical accessibility of the corresponding many-body configurations.
 
As illustrated in Fig.~\ref{fig:overview}(c), different detuning conditions give rise to three distinct dynamical regimes. 
In the deconfined regime, weakly detuned local conversions allow bubbles to nucleate and grow, establishing extensive connectivity across the many-body configuration space.
In the confined regime, strong detuning suppresses local conversion, leaving the false-vacuum configuration largely isolated in configuration space.
However, spatially selective resonances can couple otherwise effectively frozen configurations, giving rise to the resonantly confined regime. 
Figure~\ref{fig:overview}(d) visualizes the resulting dynamical connectivity across the three regimes through probability distributions and flows in configuration space.

To characterize dynamical exploration of the configuration space, we introduce the Hamming-shell probability distribution~\cite{welsh2018,DeTomasi2021,yao2023}

\begin{equation}
\Pi(d,t) =
\sum_{\boldsymbol S:\,d_{\mathrm{H}}(\boldsymbol S,\boldsymbol S^{(0)})=d}
\langle \boldsymbol S\rvert \rho(t) \lvert \boldsymbol S\rangle,
\label{eq:Pr_HS}
\end{equation}
which measures the total probability of configurations at a given Hamming distance $d$ from the initial gauge-link configuration $\boldsymbol S^{(0)}$. Here $\rho(t)$ is the state used to evaluate the observable. Within the physical sector satisfying Gauss's law, the gauge-link configuration uniquely determines the matter configuration. We therefore define the Hamming distance as $d_{\rm H}(\boldsymbol S,\boldsymbol S^{(0)})=\sum_{l=1}^{L-1}|S^z_{l,l+1}-S^{z,(0)}_{l,l+1}|$, which counts the number of flipped gauge links relative to the initial configuration. 

Figure~\ref{fig:paths}(a) shows the Hamming-shell probability distributions at three representative parameter points. In the deconfined regime, probability spreads across a broad range of Hamming shells, indicating extensive configuration-space exploration. In the confined regime, it remains concentrated near the initial configuration. By contrast, in the resonantly confined regime, probability exhibits pronounced oscillatory excursions across multiple Hamming shells, reflecting recurrent access to configurations at larger Hamming distances despite the restricted connectivity.

To further quantify these dynamics, we consider two parameter paths, $h=m$ and $h=2m$, which exhibit distinct resonance conditions under Gauss's law. We examine the return probability $P_{\rm ret}(t)=\Pi(0,t)$ and the mean Hamming distance $D(t)=\sum_d d\,\Pi(d,t)$, which quantify the probability of returning to the initial configuration and the average number of gauge links flipped relative to it, respectively.

Figures~\ref{fig:paths}(b) and (c) compare the experimental results with matrix product state (MPS) simulations of the BH model, including decoherence effects (see Methods). The simulations capture the experimental trends. Along $h=m$ (see Fig.~\ref{fig:paths}(b)), a single bubble degenerate with the false vacuum must span two links, which is forbidden by Gauss's law. Increasing $m$ progressively suppresses the dynamics, resulting in slower decay of the return probability and reduced growth of the mean Hamming distance. 

In contrast, along $h=2m$ (see Fig.~\ref{fig:paths}(c)), local conversions are resonant for odd~$l$ and off-resonant for even~$l$. Pronounced return-probability revivals are already present at small $m$, with little further enhancement as $m$ increases. Meanwhile, the mean Hamming distance exhibits persistent oscillations without a substantial decrease in amplitude. These observations indicate that spatially selective resonances sustain constrained many-body dynamics that are relatively insensitive to increasing field strengths. \\

\noindent
\textbf{\large{Spatial response to a local perturbation}}\\
Having characterized the dynamics in configuration space, we turn to the real-space propagation of a local perturbation. Motivated by the local defect protocol proposed in 
Ref.~\cite{desaules2024}, we compare the evolution of the false vacuum with that of a defect state $\ket{\mathrm{Defect}}=\hat T_c\ket{\mathrm{FV}}$, prepared by applying the local conversion operator $\hat T_c$ to the central three-site unit of the false vacuum, creating a particle--antiparticle pair, as illustrated in Fig.~\ref{fig:response}(a).

We quantify the spatial response at link offset $\delta l=l-c$, relative to the central perturbed link, by the difference in gauge-link spin expectation values,
\begin{equation}
\Delta S_{\delta l}^z(t)=
\langle\hat S_{l,l+1}^z(t)\rangle_{\mathrm{Defect}}
-\langle\hat S_{l,l+1}^z(t)\rangle_{\mathrm{FV}}.
\end{equation}
The squared response provides a lower bound on the
corresponding state-dependent squared commutator, 
connecting the measured spatial response to operator spreading (see Supplementary Information). A nonzero response indicates that the effect of the central perturbation is detectable at link offset $\delta l$ and time $t$.

Figure~\ref{fig:response}(b--d) compares the spatial responses across three dynamical regimes. 
In the weak-field regime, the response spreads outward from the central perturbation, with appreciable signals gradually emerging on more distant links. 
This spatial spreading reflects the propagation of the local perturbation, consistent with the extensive connectivity of the accessible Hilbert space. 

In contrast, both strong-field regimes exhibit restricted spatial spreading but distinct local dynamics.
In the strongly detuned regime, the response remains nearly unchanged at the central link, with negligible signals elsewhere. In the strong-field resonant regime, pronounced oscillations occur at the central link, while the response remains largely confined to the perturbed region, consistent with localized resonant conversions. 
Notably, despite the more pronounced dynamics across Hamming shells in the resonant regime, the spatial response remains localized near the center, indicating that enhanced configuration-space dynamics do not necessarily lead to broader spatial propagation.\\

\begin{figure}[t]
\includegraphics[width=1\linewidth]{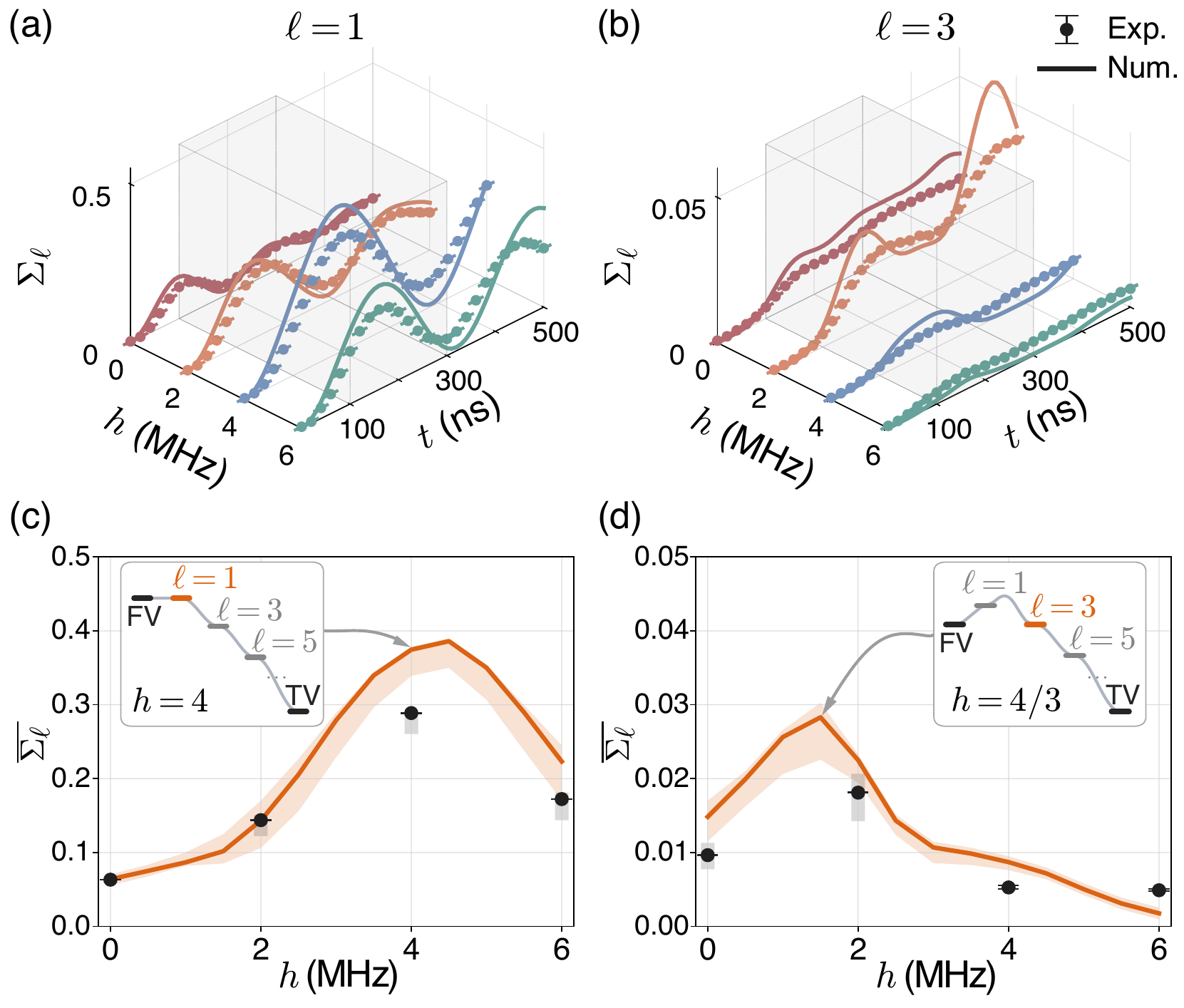}\\
\caption{
Electric-flux bubbles of different lengths at fixed $m=2$. (a),(b) Time evolution of the densities of bubbles with $\ell=1$ and $\ell=3$, respectively, for different $h$. (c),(d) Corresponding time-averaged bubble densities over the gray-shaded time window ($100$--$300$ ns) in (a),(b), respectively, as functions of $h$. The distinct maxima reflect the length-dependent resonances governing bubble formation. Experimental error bars represent $1\sigma$ uncertainties from bootstrap resampling of measurement shots. 
Shaded bands indicate the variation in time averages upon shifting the averaging window by $\pm 40$ ns while keeping its duration fixed. The insets schematically illustrate the energy levels of the false vacuum (FV), the true vacuum (TV), and single-bubble states with different lengths $\ell$, highlighting the corresponding resonance conditions.}
\label{fig:bubbles}
\end{figure}

\noindent
\textbf{\large{Field-controlled bubble formation}}\\
The restricted spatial response despite pronounced local resonant dynamics motivates an examination of how applied fields control electric-flux bubbles of different lengths. We investigate their dynamical densities following a quantum quench, extending recent studies of bubble nucleation and dynamics~\cite{vodeb2025,chao2026}.

We define an electric-flux bubble as a contiguous string of gauge links with spin orientations reversed relative to the initial false vacuum. The density of bubbles of exactly length $\ell$ is 
\begin{equation}
    \Sigma_\ell(t)=\frac{1}{L-1}\sum_{j=1}^{L-\ell}
    \left\langle
    \hat P^+_{j-1}
    \left[\prod_{k=0}^{\ell-1}\hat P^-_{j+k}\right]
    \hat P^+_{j+\ell}
    \right\rangle_t,
\end{equation}
where $\hat P_j^\pm=\frac12\pm(-1)^{j+1}\hat S^z_{j,j+1}$ project onto project onto the electric-flux states with $E_{j,j+1}=\pm1/2$, respectively, with the boundary convention $\hat P_0^+=\hat P_L^+=1$. While the mean Hamming distance $D(t)=(L-1)\sum_{\ell=1}^{L-1}\ell\Sigma_\ell(t)$ counts the average number of flipped links, $\Sigma_\ell(t)$ resolves their contributions by bubble length.

Figures~\ref{fig:bubbles}(a) and (b) show the dynamics of $\ell=1$ and $\ell=3$ bubble densities at fixed $m=2$ for different electric-field couplings $h$. The $\ell=1$ bubbles exhibit rapid growth and pronounced field-dependent oscillations, whereas the $\ell=3$ bubbles develop more slowly and reach substantially lower densities. This contrast reflects their different formation pathways: $\ell=1$ bubbles arise from direct local conversions, 
while $\ell=3$ bubbles can form via two one-link bubbles separated by a single unflipped link, followed by conversion of that intervening link.

A bubble of length $\ell$, bounded by two matter
excitations, has a bare energy difference of $2m-\ell h$
relative to the false vacuum, yielding the resonance condition $h=2m/\ell $.
To identify these resonances, we consider the time-averaged bubble densities $\overline{\Sigma_\ell}=\frac{1}{t_2-t_1}\int_{t_1}^{t_2}\Sigma_\ell(t)\mathrm{d}t$, with $t_1=100$ and $t_2=300$ ns. As shown in Figs.~\ref{fig:bubbles}(c) and (d), the experimental results are consistent with numerical simulations, which exhibit distinct peaks near the expected resonance conditions $h=2m$ for $\ell=1$ and $h=2m/3$ for $\ell=3$. The insets illustrate the corresponding energy-level structures underlying these resonances. The shaded regions around the data points show the variation in time-averaged densities upon shifting the averaging window, with the resonance features remaining stable. These results reveal how the applied field selectively enhances bubbles of different lengths through length-dependent resonances.\\

\noindent
\textbf{\large{Conclusion and outlook}}\\
We have experimentally investigated false-vacuum dynamics in a three-level superconducting BH chain realizing a spin-$1/2$ $U(1)$ QLM. 
We show that Gauss-law constraints and local resonances jointly shape the effective connectivity of the many-body configuration space, giving rise to distinct deconfined, confined, and resonantly confined dynamics. In particular, although selective resonances enhance Hilbert-space exploration relative to the confined regime, local perturbations introduced into the false vacuum do not exhibit the extended real-space propagation observed in the deconfined regime. This highlights the distinction between configuration-space exploration and the spatial propagation of local perturbations.
Furthermore, the resonant nucleation of electric-flux bubbles demonstrates that the applied field can selectively control the length scales of emerging spatial structures during false-vacuum decay.

The realization of the QLM relies on second-order tunneling processes in the underlying BH system, placing stringent demands on experimental coherence and control precision, particularly when exploiting higher transmon levels beyond the conventional qubit subspace. Improved coherence and control could enable access to higher-order resonances and longer timescales, facilitating the preparation and dynamical investigation of larger electric-flux bubbles and their propagation and mutual interactions. Extending this superconducting platform to higher-dimensional geometries and non-Abelian QLMs would further open new opportunities to investigate non-equilibrium phenomena in more complex LGTs.\\

\noindent
\textbf{\large{Methods}}\\
\noindent
\textbf{Superconducting quantum processor and experimental protocol}\\
\noindent
Our superconducting quantum processor comprises 72
frequency-tunable transmon qubits interconnected by
flux-tunable couplers. We select
a one-dimensional chain of up to 35 qubits and exploit their three lowest energy levels.
Nearest-neighbor interactions are controlled by the tunable couplers, while independent microwave XY
and flux Z pulses control the qubit states and the
qubit and coupler frequencies, respectively.

This superconducting quantum chain is effectively described by the one-dimensional BH Hamiltonian~\cite{hacohengourgy2015,roushan2017,mansikkamaki2022},
\begin{equation}
\hat H_{\rm BH}=
J\sum_{i=1}^{N-1}
(\hat b_i^\dagger\hat b_{i+1}+\mathrm{h.c.})-\frac{U}{2}\sum_{i=1}^{N}\hat n_i(\hat n_i-1)
+\sum_{i=1}^{N}\omega_i\hat n_i,
\label{eq:BH}
\end{equation}
where $\hat b_i$ is the bosonic annihilation operator at site $i$,
$\hat n_i=\hat b_i^\dagger\hat b_i$ is the corresponding number operator, and $\omega_i$
denotes the onsite frequency.
The nearest-neighbor coupling and onsite interaction
strength are $J\simeq6.75$ MHz and $U\simeq189.7$ MHz,
respectively.
The mean energy relaxation and Ramsey coherence times
are $T_1=53.49~\mu\mathrm{s}$ and
$T_2^*=5.36~\mu\mathrm{s}$, respectively.

The false-vacuum product state is prepared with the
couplers at their idle points.
Each doubly occupied site is initialized in
$\ket{2}$ by consecutive transition-selective
$X_\pi^{10}$ and $X_\pi^{21}$ pulses.
The initial-state fidelity, defined as
$F_{\mathrm{init}}
=\sqrt{\langle\psi_0|\rho(0)|\psi_0\rangle}$,
is $98.27\%$ and $93.19\%$ for the 27- and 35-qubit
configurations, respectively.
Following state preparation, the qubits and couplers
are tuned to their prescribed operating points to
initiate the quench dynamics.
After a variable evolution time, the interactions
are switched off and the qubit states are measured
via dispersive readout, distinguishing $\ket{0}$
from $\ket{1}$ on matter sites and $\ket{0}$ from
$\ket{2}$ on gauge links.
The mean binary assignment fidelity is $79.50\%$.
Further details of device characterization,
pulse calibration and readout are provided in the
Supplementary Information.\\

\noindent
\textbf{Implementation of the quantum link model}\\
\noindent
To implement the QLM, as shown in Fig.~\ref{fig:overview}(b), 
we engineer the qubit frequencies
of the BH model according to the ideal distribution
\begin{equation}
\omega_i^{(0)}=(-1)^i\delta/2+i\Delta,
\end{equation}
with $\delta=U/2$ and $\Delta=4~\mathrm{MHz}$.
The staggered potential brings $\ket{020}$ and
$\ket{101}$ into bare-energy resonance, while the
linear tilt suppresses unwanted effective tunneling
between neighboring matter sites.
In the regime $J,\Delta\ll U$, second-order tunneling
via the intermediate states $\ket{110}$ and $\ket{011}$
generates the effective matter--gauge coupling
$\kappa\simeq4\sqrt{2}J^2/U\approx1.36$ MHz.

Following the mapping in Ref.~\cite{yang2020},
matter fields are encoded in the transmon levels
$\ket{0}$ and $\ket{1}$ on odd BH sites, while
spin-$1/2$ gauge fields are encoded in $\ket{0}$
and $\ket{2}$ on even sites.
A Jordan--Wigner transformation maps the odd-site
hard-core bosons to fermionic matter fields, while
the even-site occupations encode spin-$1/2$ gauge
fields, yielding the operator identifications
\begin{equation}
\begin{aligned}
\hat n_{2l-1}&=\hat\psi_l^\dagger\hat\psi_l,\\
\hat S^z_{l,l+1}&=(\hat n_{2l}-1)/2,\\
\hat S^+_{l,l+1}&=(\hat b_{2l}^\dagger)^2/\sqrt{2},
\end{aligned}
\end{equation}
within the encoded subspace.
The resonant three-site conversion thus realizes
the gauge-invariant matter--gauge interaction in
Eq.~\eqref{eq:QLM}.
To independently control the matter mass $m$ and electric-field coupling $h$, we then superimpose
a programmable period-four potential $W_i=[m,h/2,m,-h/2,\ldots]$ onto the resonance frequencies $\omega_i^{\mathrm{res}}$ calibrated around the ideal distribution $\omega_i^{(0)}$, giving $\omega_i=\omega_i^{\mathrm{res}}+W_i$.
The detailed derivation of the effective QLM is
provided in the Supplementary Information.\\

\noindent
\textbf{Calibration of the matter--gauge interaction}\\
\noindent
We calibrate the interaction in local
matter--gauge--matter units before applying the
programmed mass and electric-field offsets.

After correcting the distortion of the coupler Z pulses, we determine the idle frequency of each coupler
and an initial interaction (operating) point corresponding to
the target nearest-neighbor couplings.

We refine the operating points of the low-frequency qubits using long-duration Rabi measurements, with neighboring devices (qubits and couplers) biased close to their interaction configurations.
For each qubit, we fix the microwave drive frequency to the assigned qubit frequency and scan the qubit Z-pulse amplitude and drive duration. The minimum generalized Rabi frequency identifies the Z-pulse amplitude at which the qubit is resonant with the drive.
To mitigate the effects of configuration-dependent frequency shifts, we repeat the measurement with the surrounding low-frequency qubits detuned above and below their target frequencies in separate measurements, and average the resulting calibrated amplitudes.

For each three-site (matter--gauge--matter) unit, we prepare $\ket{020}$
and measure the exchange oscillations as a function
of the high-frequency-qubit Z-pulse amplitude and
interaction duration, with both couplers at their
interaction points.
The exchange oscillations locate the dressed
$\ket{020}\leftrightarrow\ket{101}$ resonance.
We then employ the covariance matrix adaptation
evolution strategy (CMA-ES) to jointly fine-tune the
Z-pulse amplitudes of the high-frequency qubit and
the two couplers, while keeping the operating points
of the low-frequency qubits fixed.
The optimization minimizes the mean absolute
deviation between the measured $P_{101}(t)$ and
the target (ideal) three-site BH dynamics.
Detailed calibration measurements and optimization
procedures can be seen in the Supplementary
Information.\\

\noindent
\textbf{Effective Hamiltonians and configuration-space connectivity}\\
\noindent
Following Refs.~\cite{surace2020,desaules2024}, we eliminate the
matter degrees of freedom using Gauss's law and map
the QLM Hamiltonian onto a constrained spin model,
\begin{equation}
\hat H_{\mathrm{spin}}
=-\kappa\sum_l\hat P_{l-1}\hat X_l\hat P_{l+1}
+\sum_l\epsilon_l\hat S_l^z,
\end{equation}
up to an additive constant, where
$\hat S_l^z\equiv\hat S_{l,l+1}^z$,
$\hat X_l=2\hat S_l^x$,
$\hat P_l=1/2-\hat S_l^z$, and
$\epsilon_l=-2m+(-1)^{l+1}h$.
The boundary projectors are determined by the fixed
boundary electric fields.

For $m,h\gg\kappa$, we derive effective Hamiltonians
using a Schrieffer--Wolff transformation, treating
the constrained spin-flip term as a perturbation to
$\hat H_0=\sum_l\epsilon_l\hat S_l^z$.
Along $h=m$, spin flips on odd and even links change
the bare energy by $m$ and $3m$ in magnitude,
respectively.
The first-order contribution within each degenerate
eigenspace of $\hat H_0$ vanishes, yielding
\begin{equation}
\hat H_{\mathrm{eff}}
=\hat H_0
+2\kappa^2\sum_l
\frac{\hat P_{l-1}\hat S_l^z\hat P_{l+1}}
{\epsilon_l}
+\mathcal{O}(\kappa^4/m^3).
\end{equation}
The effective Hamiltonian is diagonal up to second
order, such that resonant transitions between
distinct configurations require higher-order processes.

At the resonance $h=2m$, $\epsilon_l=0$ on odd links
and $\epsilon_l=-4m$ on even links.
The leading-order effective Hamiltonian reads
\begin{equation}
\hat H_{\mathrm{eff}}
=\hat H_0
-\kappa\sum_{l\,\mathrm{odd}}
\hat P_{l-1}\hat X_l\hat P_{l+1}
+\mathcal{O}(\kappa^2/m).
\end{equation}
At this order, all even-link spin operators
$\hat S_{2j}^z$ are conserved, fragmenting the
Hilbert space into dynamically disconnected sectors.
Within each sector, the dynamics reduces to
independent spin flips on odd links whose neighboring
spins are both in the down state.
Consequently, each fixed even-link spin configuration
defines a connected component of the leading-order
resonant Hamiltonian.
Higher-order processes can couple these sectors
at finite $\kappa/m$.

This fragmentation structure provides the basis for
the coarse-graining in Fig.~\ref{fig:overview}(d):
each connected component of the leading-order
resonant Hamiltonian is represented by a single
vertex.
For the 35-qubit system with 17 gauge links, 
the 4,181 physical configurations are
thus coarse-grained into $2^8=256$ vertices.
The vertex weight is defined as the time-averaged
probability
\begin{equation}
\overline{P}_A
=\frac{1}{t_2-t_1}
\int_{t_1}^{t_2}\sum_{a\in A}|\psi_a(t)|^2\,dt,
\end{equation}
while the edge weight is defined as the integrated
absolute probability current between groups $A$ and $B$,
\begin{equation}
\mathcal{A}_{AB}
=\sum_{a\in A,\,b\in B}
\int_{t_1}^{t_2}|J_{ab}(t)|\,dt,
\end{equation}
where $J_{ab}(t)=4\pi\operatorname{Im}
[\psi_a^*(t)H_{ab}\psi_b(t)]$
is the probability current from configuration $b$
to configuration $a$.
Here, $H_{ab}$ and $\psi_a(t)$ are obtained from the
full QLM Hamiltonian and its time evolution,
respectively, with $[t_1,t_2]=[400,800]$ ns.\\

\noindent
\textbf{Data analysis}\\
\noindent
To mitigate readout errors without generating configurations that violate Gauss's law, we reconstruct the underlying many-body probability distribution using maximum-likelihood estimation. The reconstruction is restricted to configurations satisfying the Gauss-law constraints and uses independently calibrated, site-resolved readout matrices that characterize the measurement-error probabilities of individual transmons. All observables are computed from the reconstructed probability distributions.

Statistical uncertainties are estimated by bootstrap resampling.
For each bootstrap replicate, we resample the experimental measurement outcomes with replacement, repeat the maximum-likelihood reconstruction, and recompute the observables. Error bars denote one standard deviation of the resulting bootstrap distributions. Further details of the readout correction and uncertainty estimation are provided in the Supplementary Information.\\

\noindent
\textbf{Numerical simulations}\\
\noindent
To numerically simulate the experimental dynamics,
we employ the BH model in Eq.~\eqref{eq:BH} with
calibrated Hamiltonian and decoherence parameters.
The local Hilbert space at each site is truncated
to the three lowest transmon levels.

Energy relaxation is incorporated through local
Lindblad jump operators
$\hat L_j=\hat b_j/\sqrt{T_{1,j}}$,
using the measured site-dependent relaxation times
$T_{1,j}$.
Dephasing is modeled by quasistatic Gaussian shifts
$\delta\omega_j$ of the onsite frequencies, with
standard deviations determined by the measured
Ramsey coherence times $T_{2,j}^*$.

The resulting open-system dynamics is simulated using the quantum-trajectory approach~\cite{daley2014}, with each pure-state trajectory represented as an MPS.
We perform time evolution with the time-dependent variational principle (TDVP)
scheme~\cite{schollwock2011,haegeman2016,paeckel2019}.
Observables are averaged over quantum-jump trajectories
and quasistatic frequency realizations.
Numerical convergence is verified with respect to
both the MPS bond dimension and the number of sampled
trajectories.

\begin{acknowledgments}
This work was supported by Ministry of Science and Technology project (Grant No. 2025YFE0217600), the National Natural Science Foundation of China (NSFC) (Grant Nos.~12404578, U25A6009, 92565301, T2322030 and 12447184), the Young Elite Scientists Sponsorship Program of the Beijing High Innovation Plan (Grant No.~20250945), the Beijing Natural Science Foundation (Grant Nos.~1262048, 1274031, JR25006), the Beijing National Laboratory for Condensed Matter Physics (Grant No.~2024BNLCMPKF022), the Innovation Program for Quantum Science and Technology (Grant No.~2026ZD0301800).
\end{acknowledgments}

\section*{Author Contributions}
{H.-T.L., Y.-Y.W. and H.F. conceived the scheme. H.-T.L. performed the experiment with assistance from Y.-H.S., K.H., C.-P.F., Z.-H.L., W.-P.Y., Q.-Y.W., J.-C.S., Y.L., C.-L.D. and K.X.
C.-H.Y., M.-L.L. and H.Y. fabricated the superconducting processor.
H.-T.L. and Y.-Y.W. analyzed the experimental data and performed the numerical simulations. Y.-H.S., K.Z., T.-M.L., Z.W., K.H. and K.X. provided guidance on experimental design, calibration and measurement procedures.  G.-H.L., C.-L.D., Z.X., X.S., D.Z., Z.-A.W. and G.X. discussed the experimental results and contributed to the preparation of the manuscript. 
H.-T.L., Y.-Y.W. and H.F. co-wrote the manuscript. Y.-H.Y., Z.-T.B., X.-Y.G., Y.-X.X., D.F., M.-X.Z., S.-L.W., J.-J.Z. and W.-D.T. contributed to discussions on the preparation of the manuscript. All authors discussed the experimental results and contributed to the preparation of the manuscript.}

\section*{Competing Interests}
The authors declare no competing interests. 

\bibliography{refe}
\end{document}

\title{Supplementary Information for ``Constrained False-Vacuum Dynamics in a Superconducting Lattice Gauge Simulator''}%

\affiliation{Beijing Key Laboratory of Fault-Tolerant Quantum Computing, Beijing Academy of Quantum Information Sciences, Beijing 100193, China}
\author{Hao-Tian Liu}
	\thanks{These authors contributed equally to this work.}
    \affiliation{Beijing National Laboratory for Condensed Matter Physics, Institute of Physics, Chinese Academy of Sciences, Beijing 100190, China}
	\affiliation{School of Physical Sciences, University of Chinese Academy of Sciences, Beijing 100049, China}
	
\author{Yong-Yi Wang}
	\thanks{These authors contributed equally to this work.}
    \affiliation{Beijing Key Laboratory of Fault-Tolerant Quantum Computing, Beijing Academy of Quantum Information Sciences, Beijing 100193, China}

\author{Chu-Hong Yang}
    \thanks{These authors contributed equally to this work.}
    \affiliation{Beijing Key Laboratory of Fault-Tolerant Quantum Computing, Beijing Academy of Quantum Information Sciences, Beijing 100193, China}

\author{Yun-Hao Shi}
    \affiliation{School of Physics, Xi’an Jiaotong University, Xi’an 710049, China}

\author{Kui Zhao}
    \affiliation{Beijing Key Laboratory of Fault-Tolerant Quantum Computing, Beijing Academy of Quantum Information Sciences, Beijing 100193, China}

\author{Mei-Ling Li}
    \affiliation{Beijing Key Laboratory of Fault-Tolerant Quantum Computing, Beijing Academy of Quantum Information Sciences, Beijing 100193, China}
\author{Tian-Ming Li}
    \affiliation{PsiSpectra Sci-Tech Co., Beijing 100190, China}  

\author{Ziting Wang}
    \affiliation{Center for Joint Quantum Studies, Department of Physics, School of Science, Tianjin University, Tianjin 300072, China}

\author{Cai-Ping Fang}
    \affiliation{Beijing National Laboratory for Condensed Matter Physics, Institute of Physics, Chinese Academy of Sciences, Beijing 100190, China}
	\affiliation{School of Physical Sciences, University of Chinese Academy of Sciences, Beijing 100049, China}	

\author{Zheng-He Liu}
    \affiliation{Beijing National Laboratory for Condensed Matter Physics, Institute of Physics, Chinese Academy of Sciences, Beijing 100190, China}
	\affiliation{School of Physical Sciences, University of Chinese Academy of Sciences, Beijing 100049, China}		

\author{Wei-Ping Yuan}
    \affiliation{Beijing National Laboratory for Condensed Matter Physics, Institute of Physics, Chinese Academy of Sciences, Beijing 100190, China}
	\affiliation{School of Physical Sciences, University of Chinese Academy of Sciences, Beijing 100049, China}

\author{Qing-Yuan Wu}
    \affiliation{Beijing National Laboratory for Condensed Matter Physics, Institute of Physics, Chinese Academy of Sciences, Beijing 100190, China}
	\affiliation{School of Physical Sciences, University of Chinese Academy of Sciences, Beijing 100049, China}	

\author{Jia-Cheng Song}
\affiliation{Beijing National Laboratory for Condensed Matter Physics, Institute of Physics, Chinese Academy of Sciences, Beijing 100190, China}
\affiliation{School of Physical Sciences, University of Chinese Academy of Sciences, Beijing 100049, China}

\author{Yu Liu}
    \affiliation{Beijing National Laboratory for Condensed Matter Physics, Institute of Physics, Chinese Academy of Sciences, Beijing 100190, China}

\author{Gui-Han Liang}
\affiliation{Beijing National Laboratory for Condensed Matter Physics, Institute of Physics, Chinese Academy of Sciences, Beijing 100190, China}
\affiliation{School of Physical Sciences, University of Chinese Academy of Sciences, Beijing 100049, China}

\author{Cheng-Lin Deng}
\affiliation{Beijing Key Laboratory of Fault-Tolerant Quantum Computing, Beijing Academy of Quantum Information Sciences, Beijing 100193, China}
    \affiliation{PsiSpectra Sci-Tech Co., Beijing 100190, China}

\author{Yi-Han Yu}
\affiliation{Beijing National Laboratory for Condensed Matter Physics, Institute of Physics, Chinese Academy of Sciences, Beijing 100190, China}
\affiliation{School of Physical Sciences, University of Chinese Academy of Sciences, Beijing 100049, China}

\author{Zhen-Ting Bao}
\affiliation{Beijing National Laboratory for Condensed Matter Physics, Institute of Physics, Chinese Academy of Sciences, Beijing 100190, China}
\affiliation{School of Physical Sciences, University of Chinese Academy of Sciences, Beijing 100049, China}

\author{Xu-Yang Gu}
\affiliation{Beijing National Laboratory for Condensed Matter Physics, Institute of Physics, Chinese Academy of Sciences, Beijing 100190, China}
\affiliation{School of Physical Sciences, University of Chinese Academy of Sciences, Beijing 100049, China}

\author{Yong-Xi Xiao}
\affiliation{Beijing National Laboratory for Condensed Matter Physics, Institute of Physics, Chinese Academy of Sciences, Beijing 100190, China}
\affiliation{School of Physical Sciences, University of Chinese Academy of Sciences, Beijing 100049, China}

\author{Da'er Feng}
\affiliation{Beijing National Laboratory for Condensed Matter Physics, Institute of Physics, Chinese Academy of Sciences, Beijing 100190, China}
\affiliation{School of Physical Sciences, University of Chinese Academy of Sciences, Beijing 100049, China}

\author{Min-Xuan Zhou}
\affiliation{Beijing National Laboratory for Condensed Matter Physics, Institute of Physics, Chinese Academy of Sciences, Beijing 100190, China}
\affiliation{School of Physical Sciences, University of Chinese Academy of Sciences, Beijing 100049, China}

\author{Shuai-Li Wang}
\affiliation{Beijing National Laboratory for Condensed Matter Physics, Institute of Physics, Chinese Academy of Sciences, Beijing 100190, China}
\affiliation{School of Physical Sciences, University of Chinese Academy of Sciences, Beijing 100049, China}

\author{Jun-Jie Zhao}
\affiliation{Beijing National Laboratory for Condensed Matter Physics, Institute of Physics, Chinese Academy of Sciences, Beijing 100190, China}
\affiliation{School of Physical Sciences, University of Chinese Academy of Sciences, Beijing 100049, China}

\author{Wen-Da Tang}
\affiliation{Beijing National Laboratory for Condensed Matter Physics, Institute of Physics, Chinese Academy of Sciences, Beijing 100190, China}
\affiliation{School of Physical Sciences, University of Chinese Academy of Sciences, Beijing 100049, China}

\author{Zhongcheng Xiang}
    \affiliation{Beijing National Laboratory for Condensed Matter Physics, Institute of Physics, Chinese Academy of Sciences, Beijing 100190, China}

\author{Xiaohui Song}
    \affiliation{Beijing National Laboratory for Condensed Matter Physics, Institute of Physics, Chinese Academy of Sciences, Beijing 100190, China}    

\author{Dongning Zheng}
    \affiliation{Beijing National Laboratory for Condensed Matter Physics, Institute of Physics, Chinese Academy of Sciences, Beijing 100190, China}

\author{Zheng-An Wang}
\affiliation{Beijing Key Laboratory of Fault-Tolerant Quantum Computing, Beijing Academy of Quantum Information Sciences, Beijing 100193, China}

\author{Guangming Xue}
    \affiliation{Beijing Key Laboratory of Fault-Tolerant Quantum Computing, Beijing Academy of Quantum Information Sciences, Beijing 100193, China}

\author{Kaixuan Huang}
    \thanks{huangkx@baqis.ac.cn}
    \affiliation{Beijing Key Laboratory of Fault-Tolerant Quantum Computing, Beijing Academy of Quantum Information Sciences, Beijing 100193, China}

\author{Haifeng Yu}
    \thanks{hfyu@baqis.ac.cn}
    \affiliation{Beijing Key Laboratory of Fault-Tolerant Quantum Computing, Beijing Academy of Quantum Information Sciences, Beijing 100193, China}
    \affiliation{Hefei National Laboratory, Hefei 230088, China}

\author{Kai Xu}
    \thanks{kaixu@iphy.ac.cn}
    \affiliation{Beijing National Laboratory for Condensed Matter Physics, Institute of Physics, Chinese Academy of Sciences, Beijing 100190, China}
    \affiliation{School of Physical Sciences, University of Chinese Academy of Sciences, Beijing 100049, China}
    \affiliation{Beijing Key Laboratory of Fault-Tolerant Quantum Computing, Beijing Academy of Quantum Information Sciences, Beijing 100193, China}
    \affiliation{Hefei National Laboratory, Hefei 230088, China}
    \affiliation{Beijing Key Laboratory of Advanced Quantum Technology, Beijing 100190, China}
    
\author{Heng Fan}
    \thanks{hfan@iphy.ac.cn}
    \affiliation{Beijing National Laboratory for Condensed Matter Physics, Institute of Physics, Chinese Academy of Sciences, Beijing 100190, China}
    \affiliation{School of Physical Sciences, University of Chinese Academy of Sciences, Beijing 100049, China}
    \affiliation{Beijing Key Laboratory of Fault-Tolerant Quantum Computing, Beijing Academy of Quantum Information Sciences, Beijing 100193, China}
    \affiliation{Hefei National Laboratory, Hefei 230088, China}
   \affiliation{Beijing Key Laboratory of Advanced Quantum Technology, Beijing 100190, China}

\maketitle
\beginsupplement
\tableofcontents
\newpage

\section{\label{sec:setup}Experimental setup}

\begin{figure*}[t]
    \centering
    \includegraphics[width=0.95\linewidth]{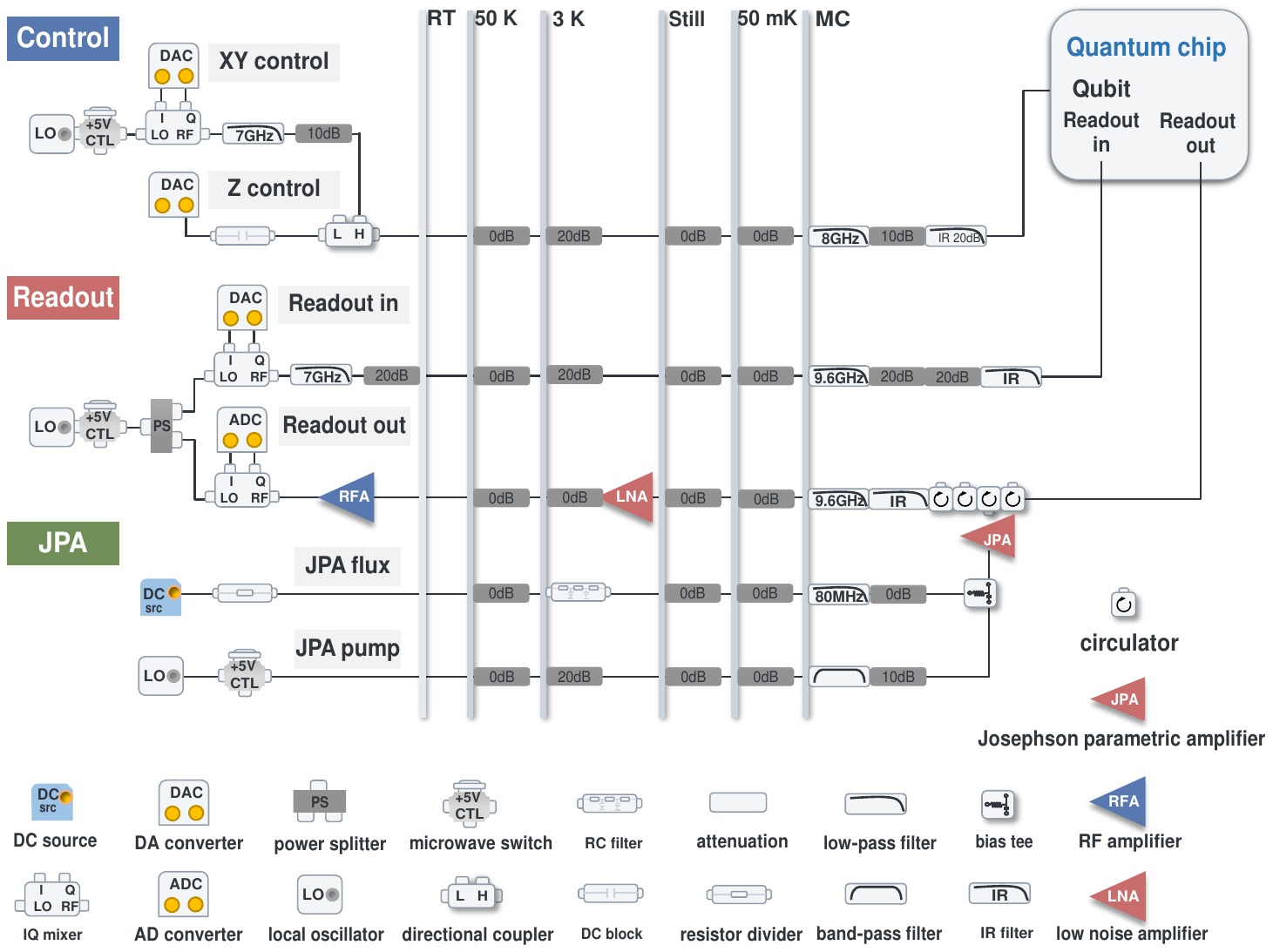}
    \caption{Experimental control and readout setup. Room-temperature
    electronics generate the qubit XY and Z signals, readout pulses,
    and JPA bias and pump signals. The cryogenic wiring includes
    attenuation and filtering at successive temperature stages.
    The readout output passes through circulators and the JPA, LNA,
    and RFA amplification chain before IQ down-conversion and
    digitization. RT and MC denote room temperature and the mixing
    chamber, respectively. Component symbols are defined in the legend.}
    \label{fig:fig0}
\end{figure*}

The experiments are performed on a 72-qubit superconducting processor,
using 35 frequency-tunable transmon qubits connected in a one-dimensional
chain through flux-tunable couplers. The processor is mounted at the mixing-chamber stage of a
dilution refrigerator. Figure~\ref{fig:fig0} shows the room-temperature
control electronics and cryogenic wiring used for qubit control and
readout.

Microwave pulses for qubit rotations are generated by mixing the
in-phase and quadrature outputs of digital-to-analog converters
(DACs) with a local oscillator (LO). Directional couplers combine the qubit XY and Z signals at room
temperature before transmission through the cryostat. Attenuators and
filters at successive temperature stages suppress thermal noise and
unwanted frequency components.

For dispersive readout, microwave probe pulses are up-converted using
an IQ mixer and sent to the chip through an attenuated and filtered
input line. The outgoing signal is routed through circulators to a
Josephson parametric amplifier (JPA) at the mixing-chamber stage,
followed by a cryogenic low-noise amplifier (LNA) and a
room-temperature RF amplifier (RFA). After IQ down-conversion, the
signal is digitized by an analog-to-digital converter (ADC).

\begin{figure}[htbp]
    \centering
    \includegraphics[width=0.85\linewidth]{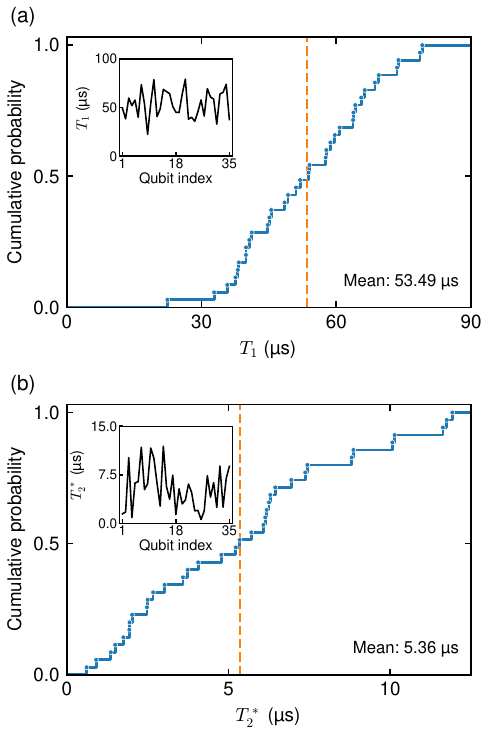}
    \caption{Coherence times of the 35 qubits used in the experiment.
    Cumulative distributions of (a) the energy-relaxation time \(T_1\)
    and (b) the Ramsey dephasing time \(T_2^*\).
    Orange vertical dashed lines mark the respective means of
    \(53.49\) and \(5.36~\mu\mathrm{s}\).
    Insets show the fitted coherence times of individual qubits,
    indexed in their order along the one-dimensional chain.}
    \label{fig:qubit-coherence}
\end{figure}

Figure~\ref{fig:qubit-coherence} shows the cumulative distributions of
the coherence times of the 35 qubits used in the chain. The mean \(T_1\) is
\(53.49~\mu\mathrm{s}\), and the mean Ramsey dephasing time
\(T_2^*\) is \(5.36~\mu\mathrm{s}\).

\section{\label{sec:state2}Preparation and Readout of the Second Excited State}

\begin{figure}[t]
    \centering
    \includegraphics[width=0.98\linewidth]{\detokenize{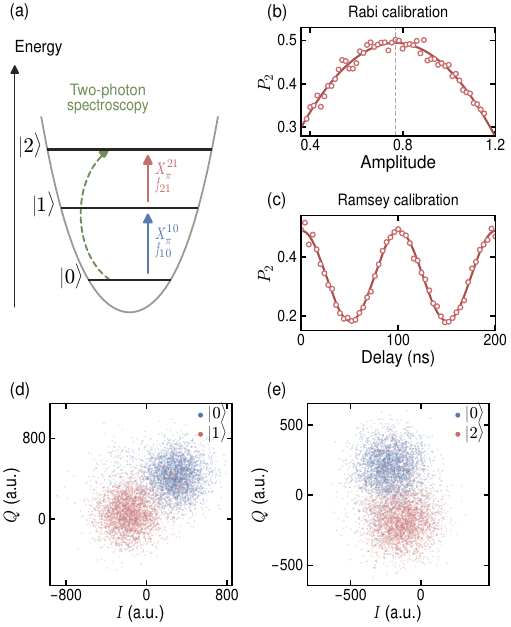}}
    \caption{Preparation, calibration, and readout of the second excited state.
    (a) Schematic of the three energy levels of a weakly anharmonic
    superconducting qubit. The dashed green arrow denotes the two-photon
    spectroscopy \(f_{2\gamma}\), while
    the solid arrows denote the consecutive \(X_{\pi}^{10}\) and
    \(X_{\pi}^{21}\).
    (b) Measured \(\ket{2}\)-state population as a function of the
    \(1\!\leftrightarrow\!2\) drive amplitude. The circles show the
    experimental data, the solid line is a quadratic fit, and the vertical
    dashed line indicates the calibrated \(\pi\)-pulse amplitude.
    (c) Ramsey oscillation in the \(\{\ket{1},\ket{2}\}\) subspace as a
    function of the delay between the two \(X_{\pi/2}^{21}\) pulses. The
    circles show the experimental data and the solid line is a sinusoidal
    fit.
    (d) Representative IQ distributions for a low-frequency matter-site
    qubit prepared in \(\ket{0}\) (blue) and \(\ket{1}\) (red).
    (e) Representative IQ distributions for a high-frequency gauge-link
    qubit prepared in \(\ket{0}\) (blue) and \(\ket{2}\) (red).}
    \label{fig:state2_cali}
\end{figure}

Superconducting qubits are weakly anharmonic oscillators whose higher
excited states can be coherently controlled using frequency-selective
microwave pulses. The three lowest energy levels and the relevant
transition-selective control pulses are schematically illustrated in
Fig.~\ref{fig:state2_cali}(a). In our implementation of the quantum link model, the matter sites are encoded in the \(\ket{0}\) and \(\ket{1}\) states, whereas the gauge links are encoded in the \(\ket{0}\) and \(\ket{2}\) states of the corresponding qubits. The elementary matter-gauge interaction is therefore represented by the local transition

\begin{equation}
\label{eq:matter-gauge-transition}
\ket{020}\leftrightarrow\ket{101},
\end{equation}

where the three entries denote the occupation states of a matter site, the intervening gauge link, and the neighboring matter site, respectively. Reliable preparation and readout of the second excited state are thus essential for implementing the gauge-invariant dynamics.

We denote the transition frequencies between \(\ket{0}\) and \(\ket{1}\), and between \(\ket{1}\) and \(\ket{2}\), by \(f_{10}\) and \(f_{21}\), respectively. Owing to the negative anharmonicity of the qubit, these frequencies approximately satisfy

\begin{equation}
\label{eq:transmon-anharmonicity}
f_{21}=f_{10}+\alpha,
\end{equation}

where \(\alpha<0\) is the anharmonicity. 

We first obtain an initial estimate of \(f_{21}\) using two-photon spectroscopy. The direct single-photon transition between \(\ket{0}\) and \(\ket{2}\) is strongly suppressed by the qubit selection rules. Under a sufficiently strong microwave drive, however, a two-photon transition can be observed near

\begin{equation}
\label{eq:two-photon-resonance}
f_{2\gamma}\simeq \frac{f_{10}+f_{21}}{2},
\end{equation}
Once \(f_{10}\) is known, the measured two-photon resonance provides an initial estimate of the \(1\!-\!2\) transition frequency,

\begin{equation}
\label{eq:f21-estimate}
f_{21}\simeq 2f_{2\gamma}-f_{10}.
\end{equation}

After obtaining an initial estimate of the \(\ket{1}\leftrightarrow\ket{2}\) 
transition frequency \(f_{21}\), we calibrate the amplitude of the 
\(X_{\pi}^{21}\) pulse, as shown in Fig.~\ref{fig:state2_cali}(b). The qubit is first prepared in \(\ket{1}\) using 
a calibrated \(X_{\pi}^{10}\) pulse. A microwave pulse with frequency \(f_{21}\) is then applied, and its amplitude is varied while 
measuring the population in \(\ket{2}\). The pulse amplitude corresponding 
to the maximum \(\ket{2}\)-state population is identified as 
\(A_{\pi}^{21}\), which implements an \(X_{\pi}^{21}\) rotation.

After calibrating \(A_{\pi}^{21}\), we refine the transition frequency 
\(f_{21}\) using Ramsey interferometry in the 
\(\{\ket{1},\ket{2}\}\) subspace, as shown in
Fig.~\ref{fig:state2_cali}(c). We first prepare the qubit in 
\(\ket{1}\), apply an \(X_{\pi/2}^{21}\) pulse, wait for a variable delay 
\(\tau\), and then apply a second \(X_{\pi/2}^{21}\) pulse before readout. 
The pulse sequence is

\begin{equation}
\label{eq:ramsey21-sequence}
\lvert 0\rangle
\xrightarrow{X_{\pi}^{10}} \lvert 1\rangle
\xrightarrow{X_{\pi/2}^{21}} \lvert \psi_1\rangle
\xrightarrow{\tau} \lvert \psi_2\rangle
\xrightarrow{X_{\pi/2}^{21}} \mathrm{readout}.
\end{equation}

For each qubit used as a gauge link, \(f_{21}\) and \(A_{\pi}^{21}\) are
calibrated independently, and the amplitude and frequency calibrations
are repeated until both parameters converge. After calibration, a
gauge-link qubit is initialized in \(\ket{2}\) by applying two consecutive
transition-selective \(\pi\) pulses,

\begin{equation}
\label{eq:state2-preparation}
\ket{2}
=
X_{\pi}^{21}X_{\pi}^{10}\ket{0}.
\end{equation}

This pulse sequence is applied to every gauge-link qubit whose initial
state is chosen to be \(\ket{2}\). To read out the prepared states in the
two encoding subspaces, we calibrate the discrimination between
\(\ket{0}\) and \(\ket{1}\) for the matter-site qubits and between
\(\ket{0}\) and \(\ket{2}\) for the gauge-link qubits. Representative IQ
distributions are shown in Fig.~\ref{fig:state2_cali}(d,e), respectively.
The assignment fidelity, averaged over the two reference states and all 35 qubits, is \(79.50\%\).

For the many-body measurements, the gauge-link readout distinguishes
the ground state from the nonzero-excitation manifold. This binary
measurement is sufficient within the ideal matter--gauge dynamical
subspace, where each gauge-link qubit occupies only \(\ket{0}\) or
\(\ket{2}\). The corresponding ideal measurement projectors are

\begin{equation}
\label{eq:binary-readout-projectors}
\Pi_0=\ket{0}\!\bra{0},
\qquad
\Pi_{\mathrm{exc}}
=
\ket{1}\!\bra{1}+\ket{2}\!\bra{2},
\end{equation}

and the measured excited-state probability is

\begin{equation}
\label{eq:excited-state-probability}
P_{\mathrm{exc}}=P_1+P_2.
\end{equation}

Because the physical \(\ket{1}\) state is absent within the ideal
dynamical subspace, this probability can be identified with the
second-excited-state population, provided that leakage into \(\ket{1}\) remains negligible.

\begin{equation}
\label{eq:state2-binary-readout}
P_{\mathrm{exc}}\simeq P_2,
\end{equation}

 This approach avoids the need to resolve the \(\ket{1}\) and \(\ket{2}\)
readout distributions separately. By reducing the readout to a
two-outcome classification problem, it can improve the assignment
fidelity and enhance robustness against slow drifts in the readout
response.

We also characterize preparation of the many-body product state
\(\ket{\psi_0}=\ket{020002000200\cdots}\) at zero interaction time.
The readout-corrected initial-state fidelity,
\(F_{\mathrm{init}}=\sqrt{\langle\psi_0|\rho(0)|\psi_0\rangle}\),
reaches \(98.27\%\) and \(93.19\%\) for the 27- and 35-qubit
configurations, respectively.

\section{\label{sec:020101_cali}Calibration of the Local
\texorpdfstring{\(\ket{020}\leftrightarrow\ket{101}\)}{020--101} Interaction}

To implement the quantum link model in a one-dimensional qubit chain, we first calibrate the local matter--gauge interaction in a three-qubit unit comprising two matter-site qubits and the intervening gauge-link qubit. In this section, we describe the calibration of this unit in three stages. We first characterize
the coupler-mediated nearest-neighbor exchange interactions. We then
calibrate the operating frequencies of the low-frequency qubits under
the interaction configuration. Finally, we directly locate the narrow
\(\ket{020}\leftrightarrow\ket{101}\) resonance and iteratively refine
the high-frequency-qubit and coupler operating points.

\subsection{Calibration of the nearest-neighbor exchange coupling}

\begin{figure*}[t]
    \centering
    \includegraphics[width=0.9\linewidth]{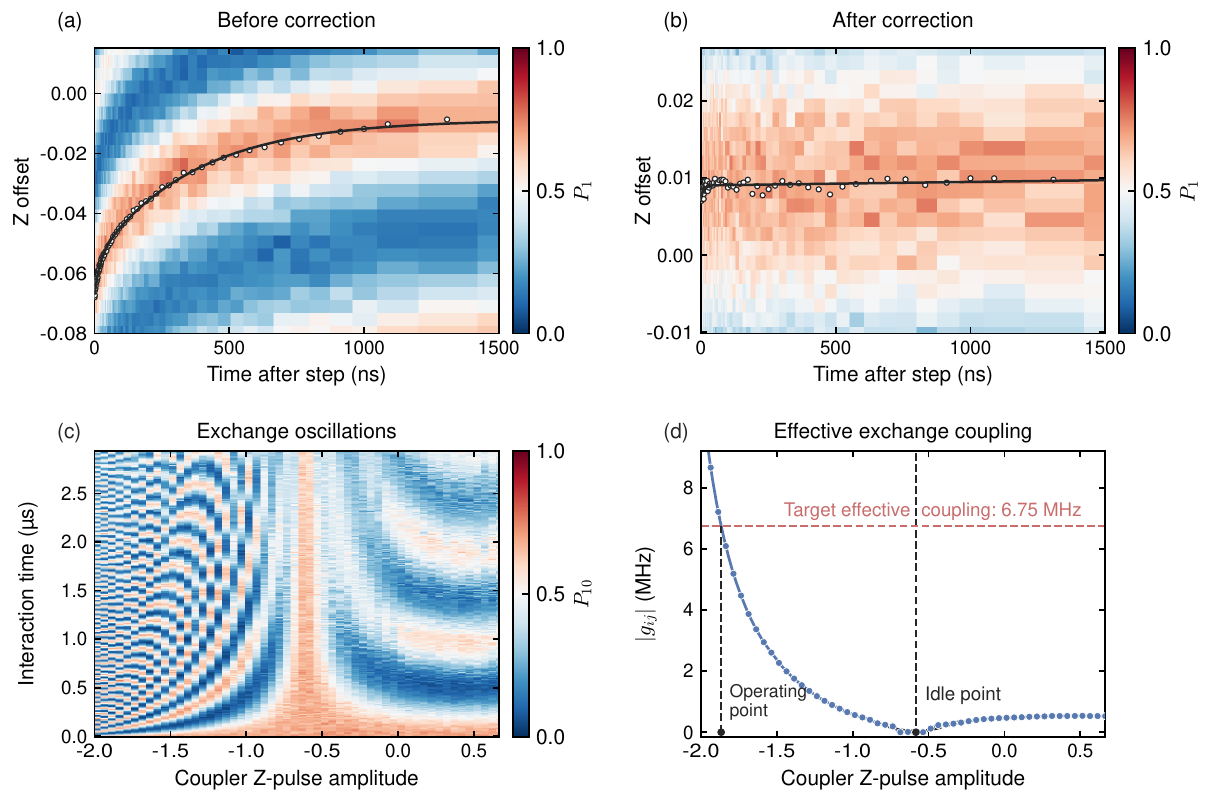}
    \caption{Calibration of the coupler-mediated nearest-neighbor exchange
    coupling. (a,b) Probe-qubit population \(P_1\) versus time after
    the falling edge of a coupler square pulse and the applied Z offset,
    before and after distortion correction, respectively. 
    (c) Measured population \(P_{10}\) as a function of the coupler
    Z-pulse amplitude and interaction time, with the two adjacent qubits
    initialized in \(\ket{10}\) and tuned into resonance.
    (d) Magnitude of the effective exchange coupling \(\lvert g_{ij}\rvert\),
extracted by fitting the population oscillations at each coupler amplitude
and shown as blue circles. The idle point corresponds to near-zero
coupling, while the operating point corresponds to the target coupling
of \(6.75~\mathrm{MHz}\).}
    \label{fig:exchange-coupling-calibration}
\end{figure*}

Z square pulses are distorted by the finite bandwidth, filtering,
and impedance mismatches of the flux-control lines~\cite{Rol2020Cryoscope}.
We characterize the coupler pulse distortion using an adjacent qubit
as a probe: after the falling edge of a square pulse, we scan the
coupler Z offset at different delays and extract the offset that
maximizes the probe population \(P_1\) following qubit--coupler
exchange~\cite{Li2025CouplerCalibration, Li2025PulseCalibration}.
Figure~\ref{fig:exchange-coupling-calibration}(a) shows pronounced
waveform distortion during the initial stage of the falling-edge
response. Dynamic compensation based on a polynomial--exponential
hybrid model effectively suppresses this distortion, yielding the
nearly time-independent peak offset shown in
Fig.~\ref{fig:exchange-coupling-calibration}(b).

For each coupler, we calibrate two flux-bias points: an idle point used
during state preparation and readout, and an interaction point used
during the many-body evolution. To obtain these points, the two
adjacent qubits are brought into resonance and initialized in the
single-excitation state \(\ket{10}\). We record the population-exchange
dynamics while varying the interaction time and the coupler flux-pulse
amplitude \(A_{c,ij}\), as presented in
Fig.~\ref{fig:exchange-coupling-calibration}(c). The oscillation frequency yields the magnitude
of the effective nearest-neighbor exchange coupling
\(\lvert g_{ij}(A_{c,ij})\rvert\), thereby providing an experimental
coupling-modulation curve~\cite{Li2025CouplerCalibration}, as shown in
Fig.~\ref{fig:exchange-coupling-calibration}(d).

The net exchange interaction contains both the direct qubit--qubit
coupling and the coupler-mediated contribution. The coupler idle point
\(A_{c,ij}^{\mathrm{idle}}\) is identified as the minimum of the measured
\(\lvert g_{ij}(A_{c,ij})\rvert\) curve, where the two contributions
approximately cancel. Biasing the couplers at these points suppresses
unwanted population exchange outside the interaction window. This
calibration is performed with the surrounding devices close to their
experimental configurations so that configuration-dependent dispersive
shifts and residual flux crosstalk are included.

The coupler interaction points are initially chosen to produce
approximately matched left and right exchange couplings of
\(g_{\mathrm{L,G}}\simeq g_{\mathrm{G,R}}\simeq6.75~\mathrm{MHz}\). This
choice is motivated by the second-order nature of the target
\(\ket{020}\leftrightarrow\ket{101}\) process, which proceeds through
the intermediate states \(\ket{110}\) and \(\ket{011}\). Expressing all
couplings and detunings in frequency units, its effective coupling near
resonance is approximately

\begin{equation}
\label{eq:three-qubit-coupling}
\left|g_{020,101}\right|
\simeq
\sqrt{2}\left|g_{\mathrm{L,G}}g_{\mathrm{G,R}}\right|
\left(\frac{1}{\Delta_{\mathrm L}}+
      \frac{1}{\Delta_{\mathrm R}}\right),
\end{equation}

where \(\Delta_{\mathrm L}=f_{10,\mathrm G}-f_{10,\mathrm L}\) and
\(\Delta_{\mathrm R}=f_{10,\mathrm G}-f_{10,\mathrm R}\). At the
\(\ket{020}\leftrightarrow\ket{101}\) resonance,
\(\Delta_{\mathrm L}+\Delta_{\mathrm R}=|\alpha_{\mathrm G}|\), where
\(\alpha_{\mathrm G}\) is the anharmonicity of the central gauge-link
qubit. For an approximately symmetric frequency arrangement, this
relation reduces to~\cite{Yang2020GaugeInvariance, Aamir2025QuantumRefrigerator}

\begin{equation}
\label{eq:three-qubit-coupling-symmetric}
\left|g_{020,101}\right|
\simeq
\frac{4\sqrt{2}\left|g_{\mathrm{L,G}}g_{\mathrm{G,R}}\right|}
{|\alpha_{\mathrm G}|}.
\end{equation}

Using $J=6.75\,\mathrm{MHz}$ and $U=189.67\,\mathrm{MHz}$, with $\lvert g_{L,G}\rvert\simeq\lvert g_{G,R}\rvert\simeq J$ and
$\alpha_G\simeq -U$, Eq.~\eqref{eq:three-qubit-coupling-symmetric} gives an effective three-qubit coupling of approximately $1.36\,\mathrm{MHz}$. A
substantially weaker pairwise coupling would slow the target swap and
increase its exposure to decoherence. Conversely, obtaining a much
stronger coupling requires biasing the coupler closer to the qubit
frequencies, which increases qubit--coupler hybridization and can
degrade the qubit coherence. We therefore use \(6.75~\mathrm{MHz}\) only
as an initial compromise. The two coupler amplitudes are subsequently
refined from the directly measured
\(\ket{020}\leftrightarrow\ket{101}\) dynamics, as described below.

\subsection{Calibration of the low-frequency-qubit operating
points}

To suppress unwanted tunneling between low-frequency qubits (next-nearest-neighbor sites) ~\cite{Yang2020GaugeInvariance}, we impose a linear frequency gradient with an \(8~\mathrm{MHz}\) spacing between consecutive low-frequency qubits along the chain. Spectroscopy of each qubit with the other devices at their idle points provides the relation between its transition frequency and the applied Z-pulse amplitude, but this relation alone does not determine the operating point with the required accuracy. In the interaction
configuration, residual flux crosstalk and dispersive shifts from the
surrounding qubits and couplers modify the actual qubit frequency. We
therefore refine the operating point of every low-frequency qubit in
situ, with the neighboring devices biased close to their experimental
working configuration.

\begin{figure}[htbp]
    \centering
    \includegraphics[width=0.98\linewidth]{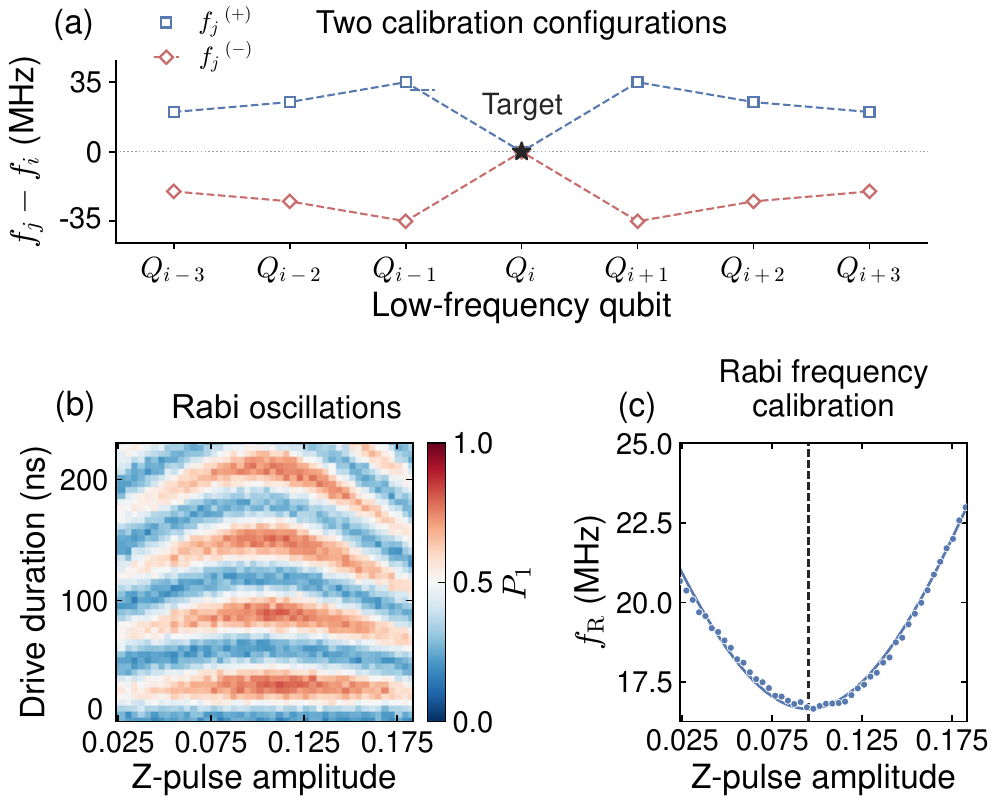}
    \caption{Calibration of the low-frequency-qubit operating point.
    (a) Two symmetric frequency configurations used to calibrate the
    target qubit \(Q_i\) at frequency \(f_i\). Only low-frequency qubits
    are shown. The surrounding qubits are detuned above or below \(f_i\)
    by \(35\), \(25\), and \(20~\mathrm{MHz}\), according to their distance
    from the target. Blue squares and red diamonds indicate the two
    configurations, respectively; the black star marks the target qubit.
    The vertical axis shows the frequency offset from \(f_i\), and the
    site indices enumerate only the low-frequency qubits.
    (b) Representative measured \(P_1\) as a function of the target-qubit
    Z-pulse amplitude and microwave drive duration for \(Q_i\).
    (c) Rabi frequency \(f_{\mathrm R}=\Omega_{\mathrm R}/2\pi\), extracted by fitting
    the population oscillations at each Z-pulse amplitude (blue circles). The solid curve is a fit to the generalized
    Rabi frequency, and the vertical dashed line marks the resonant
    Z-pulse amplitude at the fitted frequency minimum.}
    \label{fig:low-frequency-calibration}
\end{figure}

To calibrate a target qubit \(Q_i\) at its assigned frequency \(f_i\),
we temporarily detune the surrounding low-frequency qubits from \(f_i\),
with detuning magnitudes chosen according to their distance from \(Q_i\).
We perform the calibration twice, placing all surrounding low-frequency
qubits above \(f_i\) in one configuration and below \(f_i\) in the other,
as illustrated in Fig.~\ref{fig:low-frequency-calibration}(a).
These symmetric configurations are used to reduce the calibration bias
associated with coupling-induced frequency shifts:

\begin{equation}
\label{eq:low-frequency-configurations}
f_j^{(\pm)}=f_i\pm\Delta_{ij},
\end{equation}

where

\begin{equation}
\label{eq:low-frequency-detuning-layout}
\Delta_{ij}=
\begin{cases}
35~\mathrm{MHz}, &
\begin{array}{@{}l@{}}\text{nearest low-frequency}\\\text{neighbors},\end{array}\\[3pt]
25~\mathrm{MHz}, &
\begin{array}{@{}l@{}}\text{next-nearest low-frequency}\\\text{neighbors},\end{array}\\[3pt]
20~\mathrm{MHz}, &
\begin{array}{@{}l@{}}\text{more distant}\\\text{low-frequency qubits}.\end{array}
\end{cases}
\end{equation}

The larger detuning assigned to the closest low-frequency qubits
suppresses unwanted exchange and frequency collisions with the devices
that most strongly affect the target qubit. In the two configurations,
all surrounding low-frequency qubits are placed either above or below
the target frequency according to the corresponding value of
\(\Delta_{ij}\). The relevant couplers are placed at the approximate
interaction points obtained from the pairwise calibration, while the
intervening high-frequency qubits are placed near their estimated
operating points.

For each frequency configuration, we apply a microwave drive at \(f_i\)
and scan both the flux-pulse amplitude \(A_{Z,i}\) of the target qubit
and the drive duration \(t\). This produces a two-dimensional long-Rabi
measurement of \(P_1(A_{Z,i},t)\), as shown in
Fig.~\ref{fig:low-frequency-calibration}(b). For a fixed drive amplitude, the
generalized Rabi frequency is

\begin{equation}
\label{eq:long-rabi-frequency}
\begin{aligned}
\Omega_{\mathrm R}(A_{Z,i})
&=\sqrt{\Omega_{\mathrm d}^{2}+\Delta_i^{2}(A_{Z,i})},\\
\Delta_i(A_{Z,i})
&=2\pi\left[f_{10,i}(A_{Z,i})-f_i\right],
\end{aligned}
\end{equation}

where \(\Omega_{\mathrm d}\) is the resonant drive strength, \(f_{10,i}(A_{Z,i})\) denotes the actual
\(\ket{0}\leftrightarrow\ket{1}\) transition frequency of the target
qubit \(Q_i\) under a Z pulse with amplitude \(A_{Z,i}\). The
resonant flux amplitude is identified from the long-Rabi oscillations
by the vanishing detuning, which corresponds to the minimum generalized
Rabi frequency together with a large oscillation contrast
[Fig.~\ref{fig:low-frequency-calibration}(c)]. The two
symmetric frequency configurations give optimized amplitudes
\(A_{Z,i}^{(+)}\) and \(A_{Z,i}^{(-)}\). We use their average,

\begin{equation}
\label{eq:low-frequency-operating-amplitude}
A_{Z,i}^{\mathrm{op}}
=\frac{A_{Z,i}^{(+)}+A_{Z,i}^{(-)}}{2},
\end{equation}

as the final low-frequency-qubit operating point. Averaging the two
results reduces the sensitivity of the calibrated value to
configuration-dependent frequency shifts. The same procedure is
applied independently to all low-frequency qubits.

\begin{figure*}[t]
    \centering
    \includegraphics[width=0.98\linewidth]{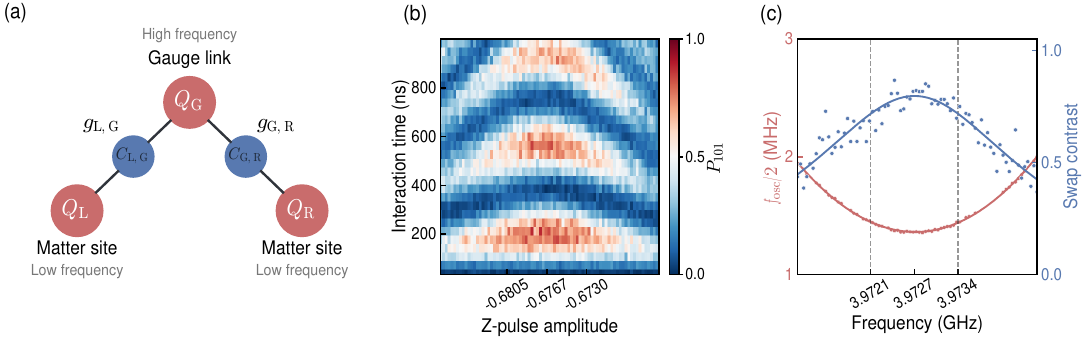}
    \caption{Three-qubit unit and calibration of the high-frequency-qubit
    operating point.
    (a) Red circles denote the matter-site qubits \(Q_{\mathrm L}\) and
    \(Q_{\mathrm R}\) and the gauge-link qubit \(Q_{\mathrm G}\).
    Blue circles denote the flux-tunable couplers \(C_{\mathrm{L,G}}\)
    and \(C_{\mathrm{G,R}}\), which control the nearest-neighbor exchange
    couplings \(g_{\mathrm{L,G}}\) and \(g_{\mathrm{G,R}}\).
    (b) Measured \(P_{101}\) as a function of the high-frequency-qubit
    Z-pulse amplitude and interaction time, starting from 
    \(\ket{020}\) with both couplers at their interaction points.
    (c) Half the oscillation frequency (red circles, left axis)
    and fitted swap contrast (blue circles, right axis). The red curve
    is a local quadratic fit. The blue curve is a Lorentzian fit to
    the peak-to-trough contrast extrapolated to zero interaction time. The black vertical dashed lines mark the two positions where
    the fitted contrast reaches \(90\%\) of its maximum, at approximately \(3.9721\) and
    \(3.9734~\mathrm{GHz}\), defining an operating-window width of
    approximately \(1.3~\mathrm{MHz}\).}
    \label{fig:high-frequency-swap-calibration}
\end{figure*}

\subsection{\label{subsec:CaliQF}Calibration of the high-frequency-qubit operating point}

After the low-frequency-qubit and pairwise-coupling calibrations, we
determine the high-frequency-qubit operating point from the local
three-qubit dynamics. Figure~\ref{fig:high-frequency-swap-calibration}(a)
shows the three-qubit unit, with the left matter-site qubit, central
gauge-link qubit, and right matter-site qubit denoted by
\(Q_{\mathrm L}\), \(Q_{\mathrm G}\), and \(Q_{\mathrm R}\), respectively.
The central qubit \(Q_{\mathrm G}\) is operated at a higher frequency
than the two outer qubits. Two flux-tunable couplers independently
control the nearest-neighbor interactions on the left and right sides
of the unit. The bare energies of the two states involved in the target
transition are

\begin{equation}
\label{eq:020101-bare-energies020}
\frac{E_{020}}{h_{\mathrm{P}}}
=f_{10,\mathrm G}+f_{21,\mathrm G}
=2f_{10,\mathrm G}+\alpha_{\mathrm G},
\end{equation}

\begin{equation}
\label{eq:020101-bare-energies101}
\frac{E_{101}}{h_{\mathrm{P}}}
=f_{10,\mathrm L}+f_{10,\mathrm R}.
\end{equation}

Their bare resonance condition therefore gives the initial estimate

\begin{equation}
\label{eq:high-frequency-initial-estimate}
f_{10,\mathrm G}
=\frac{f_{10,\mathrm L}+f_{10,\mathrm R}-\alpha_{\mathrm G}}{2}.
\end{equation}

This bare-frequency estimate provides a starting point for the experimental calibration. When the two couplers are pulsed to their interaction points, the couplings shift the energies of the three-qubit states and can move the \(\ket{020}\leftrightarrow\ket{101}\) resonance away from the estimated frequency. We therefore determine the operating point experimentally by scanning the high-frequency-qubit frequency with both couplers set to their interaction points and measuring the resulting population exchange.

Starting from the bare-frequency estimate, we directly locate the dressed resonance by preparing the three-qubit system in \(\ket{020}\). The central qubit is excited to \(\ket{2}\) using the calibrated sequence \(X_{\pi}^{21}X_{\pi}^{10}\), while the two outer qubits remain in \(\ket{0}\). The three qubits and the two couplers are then simultaneously pulsed to their operating points. We first perform a coarse scan of the central-qubit flux-pulse amplitude at a fixed interaction time to identify the narrow region in which population is transferred to \(\ket{101}\). Within this region, we subsequently scan both the flux-pulse amplitude and the interaction duration to obtain a high-resolution exchange chevron [Fig.~\ref{fig:high-frequency-swap-calibration}(b)].

The population oscillations at each scanned amplitude are fitted to a damped cosine to extract the oscillation frequency \(f_{\mathrm{osc}}\) and swap contrast. Within an ideal two-state description of the \(\{\ket{020},\ket{101}\}\) subspace, diagonalizing the effective Hamiltonian gives
\begin{equation}
\label{eq:020101-oscillation-frequency}
f_{\mathrm{osc}}
=\Bigl[4\lvert g_{020,101}\rvert^{2}+(\delta_{020,101}/
h_{\mathrm{P}})^{2}\Bigr]^{1/2},
\end{equation}
where \(\delta_{020,101}\) is the effective energy mismatch between the two states. At resonance, \(\delta_{020,101}=0\), so Eq.~\eqref{eq:020101-oscillation-frequency} reduces to \(f_{\mathrm{osc}}=2\lvert g_{020,101}\rvert\). The minimum of the quadratic fit in Fig.~\ref{fig:high-frequency-swap-calibration}(c) gives a resonant oscillation frequency of \(f_{\mathrm{osc}}\simeq2.72~\mathrm{MHz}\), corresponding to an effective coupling of approximately \(1.36~\mathrm{MHz}\).

Efficient population exchange requires the two states to be near resonance, as also demonstrated in superconducting three-qubit experiments involving the same \(\ket{020}\leftrightarrow\ket{101}\) process~\cite{Aamir2025QuantumRefrigerator}. The small effective coupling makes the exchange sensitive to frequency detuning. Defining the operating window as the frequency interval over which the fitted swap contrast remains at least \(90\%\) of its fitted maximum, the representative measurement gives a window from \(3.9721\) to \(3.9734~\mathrm{GHz}\), with a width of approximately \(1.3~\mathrm{MHz}\) [Fig.~\ref{fig:high-frequency-swap-calibration}(c)]. The narrow operating window motivates a final joint refinement of the high-frequency-qubit and coupler control amplitudes.

The calibrated resonance and coupler operating points provide the initial
parameters for a final joint optimization. We use covariance matrix
adaptation evolution strategy (CMA-ES) to refine the Z-pulse amplitudes
of the central high-frequency qubit and its two adjacent couplers,
while keeping the low-frequency-qubit operating points fixed. For each
candidate parameter set, we prepare \(\ket{020}\) and measure the
time-dependent population \(P_{101}(t)\). The optimization minimizes
the mean absolute deviation between the measured population and the
target three-qubit theoretical dynamics over the sampled evolution
times. The target dynamics are calculated using the Bose--Hubbard parameters specified above.
This procedure jointly refines the resonance condition and population-exchange
dynamics. All surrounding qubits and couplers are biased close to their
many-body experimental configurations throughout this calibration.
The complete procedure is repeated for every local
matter--gauge--matter unit used in the quantum simulation.

\begin{figure}[b]
    \centering
    \includegraphics[width=0.98\linewidth]{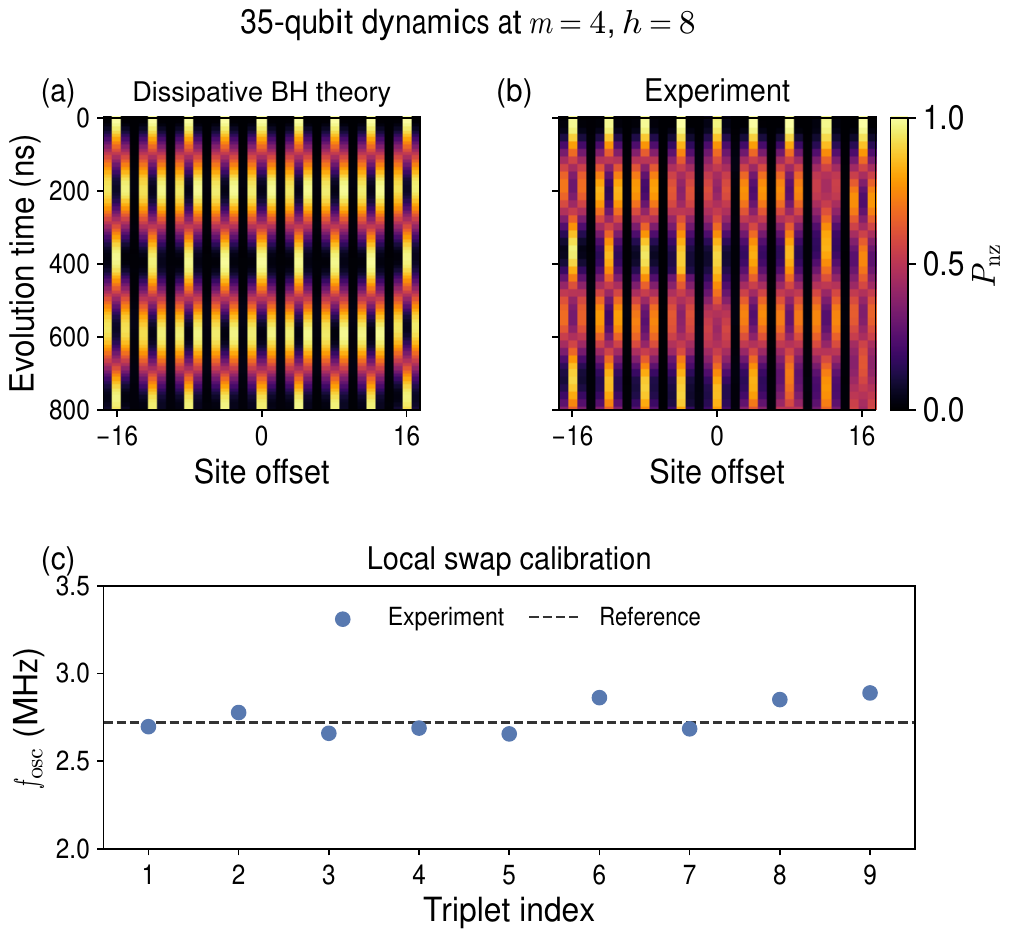}
    \caption{Occupation dynamics and local swap calibration for the
    35-qubit chain at \(m=4\) and \(h=8\).
    (a) Dissipative Bose--Hubbard prediction. (b) Experimental results.
    (c) Measured local \(\ket{020}\leftrightarrow\ket{101}\) oscillation
    frequencies (blue circles) and the reference frequency
    (black dashed line). The measured triplets are numbered in the
    order in which they appear along the chain.}
    \label{fig:m4h8-error-analysis}
\end{figure}

\subsection{Residual inhomogeneity after calibration}
Although each matter--gauge--matter unit is calibrated
individually, the resulting local exchange frequencies are
not perfectly uniform across the chain. We illustrate this
residual inhomogeneity using a representative parameter set
with \(m=4\) and \(h=8\).

Figures~\ref{fig:m4h8-error-analysis}(a) and (b) compare the dissipative
Bose--Hubbard prediction and the reconstructed 35-qubit dynamics for 
this parameter set, starting from~\(\ket{02000200\cdots20}\). Both 
panels show \(P_{\mathrm{nz},i}\) on the same color scale, allowing 
for a direct comparison of the occupation dynamics.

To quantify the residual variations in local exchange
frequencies, we compare the oscillation frequency extracted
from each calibration trace with a reference frequency \(f_{\mathrm{ref}}=2.72~\mathrm{MHz}\).
For triplet \(i\), the absolute relative deviation is
\begin{equation}
\label{eq:local-swap-frequency-deviation}
\varepsilon_i=
\frac{\bigl|f_{\mathrm{osc},i}^{\mathrm{exp}}-f_{\mathrm{ref}}\bigr|}
     {f_{\mathrm{ref}}}.
\end{equation}
The mean absolute relative frequency deviation across the nine units
with clear swap oscillations is \(2.92\%\)
[Fig.~\ref{fig:m4h8-error-analysis}(c)].

\section{\label{sec:mps-bh}MPS simulations of dissipative Bose-Hubbard dynamics}
To numerically simulate the experimental dynamics,
we employ the BH model describing our superconducting
qubit array with calibrated Hamiltonian and decoherence
parameters.
The local Hilbert space at each site is truncated to
the occupation numbers $n_j=0,1,2$, yielding a total
Hilbert-space dimension of $3^N$.
While the BH Hamiltonian conserves the total particle
number, energy relaxation induces transitions between
different particle-number sectors, with the total
particle number bounded by its initial value.
Even with this restriction, direct state-vector
simulations remain computationally prohibitive for
the largest chain considered here ($N=35$).

Energy relaxation is incorporated using the measured
site-dependent relaxation times $T_{1,j}$, while
dephasing is modeled by quasistatic Gaussian shifts
$\delta\omega_j$ of the onsite frequencies, with
standard deviations determined by the measured
Ramsey coherence times $T_{2,j}^*$.
For each realization of $\boldsymbol{\delta\omega}$,
the dynamics is governed by the Lindblad master equation
\begin{equation}
\frac{d\rho}{dt}
=-2\pi i[H_{\boldsymbol{\delta\omega}},\rho]
+\sum_j\frac{1}{T_{1,j}}
\left(
b_j\rho b_j^\dagger
-\frac{1}{2}\{b_j^\dagger b_j,\rho\}
\right),
\end{equation}
where
$H_{\boldsymbol{\delta\omega}}
=H_{\mathrm{BH}}+\sum_j\delta\omega_j n_j$.
The factor of $2\pi$ follows from our convention
$h_{\mathrm P}=1$.

To solve the Lindblad equation, we employ the
quantum-trajectory approach~\cite{daley2014}, representing each pure-state trajectory as a matrix product state (MPS).
Between successive quantum jumps, the state evolves
under the effective non-Hermitian Hamiltonian
\begin{equation}
H_{\mathrm{eff}}
=H_{\boldsymbol{\delta\omega}}
-\frac{i}{4\pi}\sum_j\frac{n_j}{T_{1,j}}.
\end{equation}
The quantum jump operator associated with energy
relaxation at site $j$ is
$L_j=b_j/\sqrt{T_{1,j}}$.
Within an infinitesimal time interval $dt$, a quantum
jump at site $j$ occurs with probability
\begin{equation}
dp_j
=dt\langle\psi(t)|L_j^\dagger L_j|\psi(t)\rangle
=\frac{dt}{T_{1,j}}
\langle\psi(t)|n_j|\psi(t)\rangle,
\end{equation}
and the state is updated as
\begin{equation}
|\psi(t)\rangle\longrightarrow
\frac{L_j|\psi(t)\rangle}
{\sqrt{\langle\psi(t)|L_j^\dagger L_j|\psi(t)\rangle}}.
\end{equation}
The total particle number is conserved between
successive quantum jumps and decreases by one
after each jump.

Time evolution between quantum jumps is performed using a two-site
time-dependent variational principle (TDVP) scheme~\cite{haegeman2011,haegeman2016},
which allows the MPS bond dimension to grow during
the evolution.
Observables are averaged over quantum-jump trajectories
and quasistatic frequency realizations.
Numerical convergence is verified with respect to both
the MPS bond dimension and the number of sampled
trajectories.

\section{Effective gauge-theory description of the Bose-Hubbard model}
The Bose--Hubbard (BH) simulator is described by
\begin{equation}
    \hat H_{\mathrm{BH}}
    =
    J\sum_j(\hat b_j^\dagger\hat b_{j+1}+\mathrm{H.c.})
    -\frac{U}{2}\sum_j\hat n_j(\hat n_j-1)
    +\sum_j\omega_j\hat n_j,
\end{equation}
where $\hat b_j^\dagger$ ($\hat b_j$) and $\hat n_j$ are the bosonic
creation (annihilation) and number operators, respectively. The
on-site frequency is
\begin{equation}
    \omega_j=(-1)^j\frac{\delta}{2}+j\Delta+W_j,
\end{equation}
where $\delta$ and $\Delta$ denote the staggered potential and
linear tilt, respectively. Here, the on-site frequency is already defined relative to the reference frequency $\omega_{\text{ref}}\approx{4.0}~\!\mathrm{GHz}$.

For $J,\ \Delta\ll U$ and $\delta=U/2$, the dominant resonant process is the three-site conversion $|101\rangle\leftrightarrow|020\rangle$.
Consider the three sites $(2l-1,2l,2l+1)$ and denote their occupation states by $\ket{abc}_l$. For $W_j=0$, the energies of the two states involved in the resonant conversion are
\begin{equation}
\begin{aligned}
    E_{101}^{(l)}
    &=\omega_{2l-1}^{(0)}+\omega_{2l+1}^{(0)}
    =-\delta+4l\Delta,\\
    E_{020}^{(l)}
    &=2\omega_{2l}^{(0)}-U
    =\delta-U+4l\Delta .
\end{aligned}
\end{equation}
Their energy difference is therefore
\begin{equation}
    E_{020}^{(l)}-E_{101}^{(l)}=2\delta-U .
\end{equation}
Thus, at $\delta=U/2$, the states $\ket{101}_l$ and $\ket{020}_l$ become degenerate, enabling the resonant second-order process
$\ket{101}_l\leftrightarrow\ket{020}_l$. The linear tilt does not
detune this two-boson conversion because the initial and final states have the same center-of-mass position.

The conversion proceeds through two virtual single-hopping intermediate states,
\begin{equation}
    \ket{101}_l\rightarrow\ket{110}_l\rightarrow\ket{020}_l,
    \quad
    \ket{101}_l\rightarrow\ket{011}_l\rightarrow\ket{020}_l .
\end{equation}
Their energies relative to the resonant initial state are
\begin{equation}
\begin{aligned}
    E_{110}^{(l)}-E_{101}^{(l)}
    &=\delta-\Delta,\\
    E_{011}^{(l)}-E_{101}^{(l)}
    &=\delta+\Delta .
\end{aligned}
\end{equation}
At $\delta=U/2$, these energy denominators are approximately $U/2$,
whereas the two resonant states remain degenerate. Consequently, the direct hopping within the resonant manifold vanishes, and the leading off-diagonal coupling appears at second order in $J$.

Using second-order perturbation theory, the matrix element between the two resonant states is
\begin{equation}
\begin{aligned}
    \bra{020}_l\hat H_{\mathrm{eff}}^{(2)}\ket{101}_l
    &=
    \sum_{a=110,011}
    \frac{
    \bra{020}_l\hat V\ket{a}_l
    \bra{a}_l\hat V\ket{101}_l}
    {E_{101}^{(l)}-E_a^{(l)}}\\
    &=
    -\sqrt{2}J^2
    \left(
    \frac{1}{\delta-\Delta}
    +\frac{1}{\delta+\Delta}
    \right)\\
    &=-\frac{2\sqrt{2}J^2\delta}{\delta^2-\Delta^2}.
\end{aligned}
\end{equation}
Here, each of the two hopping paths contributes a factor $\sqrt{2}J^2$;
the factor $\sqrt{2}$ arises from the bosonic enhancement of the second
hop, which creates two bosons on the central site. We define
\begin{equation}
    \kappa=
    \sqrt{2}J^2
    \left(
    \frac{1}{\delta-\Delta}
    +\frac{1}{\delta+\Delta}
    \right)
    =
    \frac{2\sqrt{2}J^2\delta}{\delta^2-\Delta^2}.
\end{equation}
At the resonance $\delta=U/2$ and for $\Delta\ll U$, this reduces to
\begin{equation}
    \kappa\simeq\frac{4\sqrt{2}J^2}{U}
    \left[1+\mathcal{O}\!\left(\frac{\Delta^2}{U^2}\right)\right].
\end{equation}

The corresponding effective conversion operator is
\begin{equation}
    \hat H_{\mathrm{conv}}
    =
    -\frac{\kappa}{\sqrt{2}}
    \sum_{l=1}^{L-1}
    \left[
    (\hat b_{2l}^\dagger)^2
    \hat b_{2l-1}\hat b_{2l+1}
    +\mathrm{H.c.}
    \right].
\end{equation}
The normalization ensures that
\begin{equation}
    \bra{020}_l
    \left[
    -\frac{\kappa}{\sqrt{2}}
    (\hat b_{2l}^\dagger)^2
    \hat b_{2l-1}\hat b_{2l+1}
    \right]
    \ket{101}_l
    =-\kappa,
\end{equation}
so that $\kappa$ is directly the magnitude of the resonant
$\ket{101}\leftrightarrow\ket{020}$ matrix element.

Then considering
$W_j=[m,h/2,m,-h/2,\ldots]$ with
\begin{equation}
    \sum_jW_j\hat n_j=
    m\sum_{l=1}^{L}\hat n_{2l-1}
    +\frac{h}{2}\sum_{l=1}^{L-1}
    (-1)^{l+1}\hat n_{2l},
\end{equation}
we finally obtain the effective Hamiltonian
\begin{equation}
\begin{aligned}
    \hat H_{\mathrm{eff}}
    ={}&
    -\frac{\kappa}{\sqrt{2}}
    \sum_{l=1}^{L-1}
    \left[
    (\hat b_{2l}^\dagger)^2
    \hat b_{2l-1}\hat b_{2l+1}
    +\mathrm{H.c.}
    \right]\\
    &+m\sum_{l=1}^{L}\hat n_{2l-1}
    +\frac{h}{2}\sum_{l=1}^{L-1}
    (-1)^{l+1}\hat n_{2l}.
\end{aligned}
\end{equation}
The same virtual hopping processes also generate diagonal energy shifts of order $J^2/U$. These leading local resonance shifts are absorbed into the calibrated operating points described in Sec.~\ref{subsec:CaliQF}. The parameters $m$ and $h$ independently control the effective matter mass and staggered electric-field coupling, respectively.

\subsection{Mapping to the U(1) quantum link model}
The relevant occupation subspace consists of $\{|0\rangle,|1\rangle\}$
on odd sites and $\{|0\rangle,|2\rangle\}$ on even sites. We identify
odd BH sites $j=2l-1$ with matter sites and even sites $j=2l$
with gauge links. The matter fields are defined through a
Jordan--Wigner transformation,
\begin{equation}
\begin{aligned}
    \hat b_{2l-1}
    &=(-1)^l
    \exp\left(i\pi\sum_{r<l}\hat n_{2r-1}\right)
    \hat\psi_l,\\
    \hat n_{2l-1}
    &=\hat\psi_l^\dagger\hat\psi_l.
\end{aligned}
\end{equation}
The gauge fields are represented by spin-$1/2$ operators,
\begin{equation}
\begin{aligned}
    \hat S^z_{l,l+1}
    &=\frac{\hat n_{2l}-1}{2},\\
    \hat S^+_{l,l+1}
    &=\frac{(\hat b_{2l}^\dagger)^2}{\sqrt{2}},
    \qquad
    \hat S^-_{l,l+1}
    =\frac{\hat b_{2l}^2}{\sqrt{2}}.
\end{aligned}
\end{equation}
All operator identifications are understood within the
corresponding restricted occupation subspace.

With these identifications, the effective Hamiltonian becomes
the spin-$1/2$ U(1) quantum link model (QLM),
\begin{equation}
\begin{aligned}
    \hat H_{\mathrm{QLM}}
    ={}&
    -\kappa\sum_{l=1}^{L-1}
    \left(
    \hat\psi_l\hat S^+_{l,l+1}
    \hat\psi_{l+1}
    +\mathrm{H.c.}
    \right)\\
    &+m\sum_{l=1}^{L}
    \hat\psi_l^\dagger\hat\psi_l
    +h\sum_{l=1}^{L-1}
    (-1)^{l+1}\hat S^z_{l,l+1}.
\end{aligned}
\label{eq:QLM}
\end{equation}

\subsection{Mapping to the PXP model}
The physical Hilbert space of the QLM is restricted by Gauss's law,
$\hat G_l|\mathrm{phys}\rangle=0$, where, in the present
convention,
\begin{equation}
    \hat G_l
    =
    (-1)^l
    \left(
    \hat S^z_{l-1,l}
    +\hat S^z_{l,l+1}
    +\hat\psi_l^\dagger\hat\psi_l
    \right).
    \label{eq:Gausslaw}
\end{equation}
For open boundary conditions, we fix
$\hat S^z_{0,1}=\hat S^z_{L,L+1}=-1/2$.
Gauss's law then determines the matter occupation from the
neighboring gauge fields,
\begin{equation}
    \hat\psi_l^\dagger\hat\psi_l
    =
    -\hat S^z_{l-1,l}
    -\hat S^z_{l,l+1}.
\end{equation}
Since the matter occupation is restricted to zero or one,
Gauss's law forbids neighboring gauge links from simultaneously
occupying the spin-up state.
Defining the projector onto the spin-down state as
\begin{equation}
    \hat P_l=\frac{1}{2}-\hat S^z_{l,l+1},
\end{equation}
the gauge-invariant kinetic term reduces to
\begin{equation}
    \hat\psi_l\hat S^+_{l,l+1}
    \hat\psi_{l+1}+\mathrm{H.c.}
    \ \longleftrightarrow\
    2\hat P_{l-1}\hat S^x_{l,l+1}
    \hat P_{l+1}.
\end{equation}
Furthermore, summing Gauss's law over all matter sites gives
\begin{equation}
    \sum_{l=1}^{L}
    \hat\psi_l^\dagger\hat\psi_l
    =
    1-2\sum_{l=1}^{L-1}
    \hat S^z_{l,l+1}.
\end{equation}
Consequently, eliminating the matter degrees of freedom yields
the PXP Hamiltonian
\begin{equation}
\begin{aligned}
    \hat H_{\mathrm{PXP}}
    ={}&
    -2\kappa\sum_{l=1}^{L-1}
    \hat P_{l-1}\hat S^x_{l,l+1}
    \hat P_{l+1}\\
    &-\sum_{l=1}^{L-1}
    \left[2m+(-1)^l h\right]
    \hat S^z_{l,l+1},
\end{aligned}
\label{eq:PXP}
\end{equation}
where the boundary projectors are understood as identities.
Thus, the spin-$1/2$ U(1) QLM is equivalent to a PXP model
with uniform and staggered longitudinal fields within the
Gauss-law-constrained physical Hilbert space~\cite{surace2020,desaules2024}.

\begin{figure*}[htbp]
    \centering
    \includegraphics[width=0.95\linewidth]{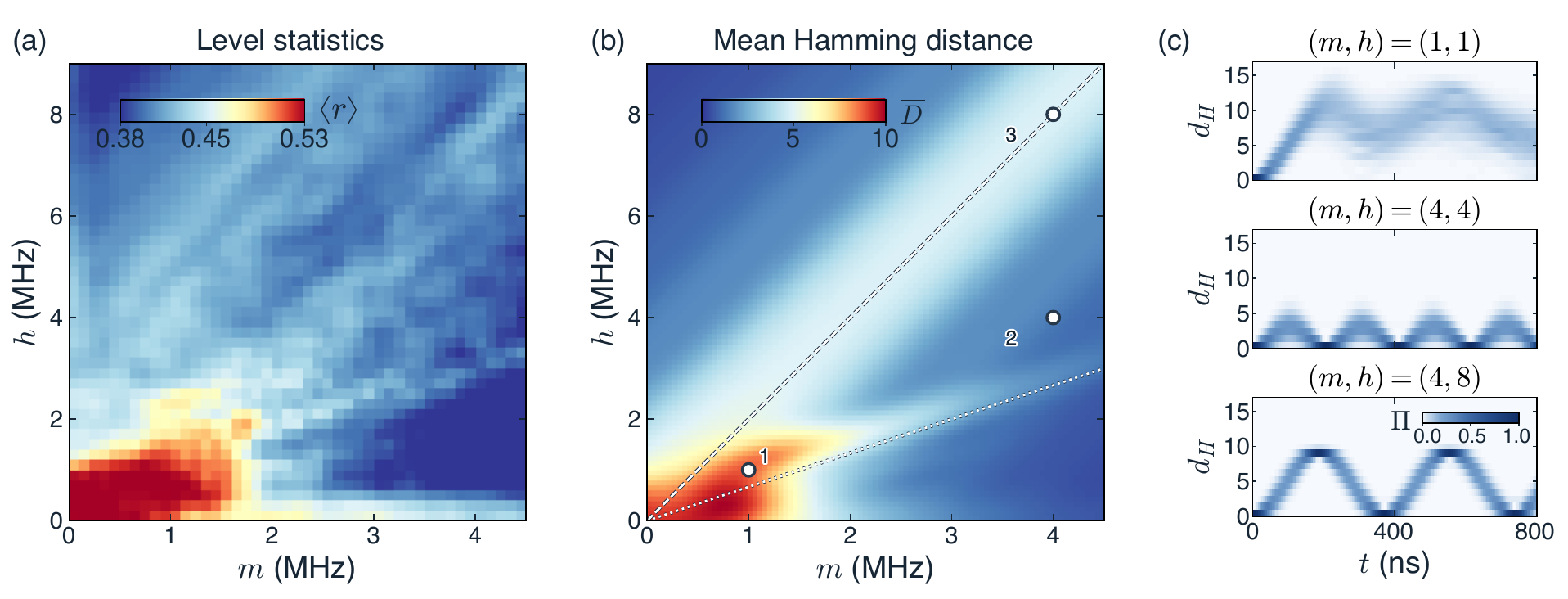}
    \caption{Spectral statistics and false-vacuum dynamics of the QLM.
        (a) Average adjacent-gap ratio $\langle r\rangle$ for the
        QLM with $N=51$ and open boundary conditions, calculated
        from the 1000 eigenstates closest to the false-vacuum
        energy.
        (b) Mean Hamming distance $\overline{D}$, averaged
        over $200$--$600~\mathrm{ns}$, for the QLM with $N=35$ and
        open boundary conditions, starting from the false vacuum initial
        state. The dashed and dotted lines indicate the
        resonance conditions $h=2m$ and $3h=2m$, respectively.
        The numbered markers indicate the three parameter
        points shown in (c).
        (c) Simulated time evolution of the Hamming-shell distributions
        $\Pi(d,t)$ for the experimental parameters in Fig.~2(a) of the
        main text, shown from top to bottom in the order 
        $(m,h)=(1,1)$, $(4,4)$, and $(4,8)~\mathrm{MHz}$.}
    \label{fig:phase-diagram}
\end{figure*}
\subsection{Spectral properties and false-vacuum dynamics}
Reference~\cite{desaules2024} reported a level-statistics phase diagram
for the periodic-boundary PXP model with $L=28$, identifying
ergodic, prethermal-chaotic, and prethermal-fragmented regimes.
Here, we calculate the corresponding spectral diagnostic for
the open-boundary QLM with $N=51$. To focus on the spectral
properties relevant to false-vacuum dynamics, we select,
at each parameter point, the 1000 eigenstates in the
reflection-even sector whose energies are closest to the
energy of the initial false-vacuum state.

For the ordered eigenenergies $E_n<E_{n+1}$, we define
\begin{equation}
    \delta_n=E_{n+1}-E_n,\qquad
    r_n=\frac{\min(\delta_n,\delta_{n+1})}
    {\max(\delta_n,\delta_{n+1})},
\end{equation}
and calculate the average gap ratio
\begin{equation}
    \langle r\rangle=\frac{1}{N_r}\sum_n r_n.
\end{equation}
For real Hamiltonians in a symmetry-resolved sector,
the Gaussian orthogonal ensemble (GOE) and Poisson
statistics give $\langle r\rangle\simeq0.53$ and
$0.386$, respectively. As shown in Fig.~\ref{fig:phase-diagram}(a),
stronger level repulsion is observed near the origin of
the $(m,h)$ parameter plane, whereas $\langle r\rangle$
decreases in parts of the parameter space at larger $m$
and $h$, indicating a crossover toward more Poisson-like
spectral statistics.

We further investigate the dynamics in a 35-site QLM
with open boundary conditions, starting from the
false-vacuum initial state. Figure~\ref{fig:phase-diagram}(b)
shows the mean Hamming distance from the initial
configuration, averaged over $200$--$600~\mathrm{ns}$,
which exhibits pronounced enhancement near the origin
and along the lines $h=2m$ and $3h=2m$.

These resonances arise from distinct processes involving
the mass and staggered electric-field terms. Along
$h=2m$, the energy compensation allows resonant
matter-pair conversion. In the strong-coupling limit,
the effective dynamics reduces to decoupled spins,
giving rise to coherent oscillations and enhanced
Hamming distances. Along $3h=2m$, the commensurate
energy changes enable correlated multi-step resonant
processes at higher orders in perturbation
theory~\cite{desaules2024}, providing additional
pathways for dynamical evolution.

Figure~\ref{fig:phase-diagram}(c) shows the simulated 
time evolution of the Hamming-distance distribution 
$\Pi(d,t)$ at three representative parameter points
used in the experiments shown in Fig.~2(a) of the main text:
$(m,h)=(1,1)$, $(4,4)$, and $(4,8)$ MHz, respectively.

\section{\label{sec:data-processing}Experimental data processing}

\begin{figure}[htbp]
    \centering
    \includegraphics[width=0.98\linewidth]{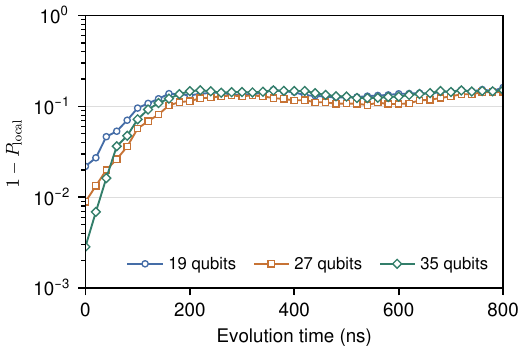}
    \caption{Mean local Gauss-law violation \(1-P_{\mathrm{local}}\) for
    the 19-, 27-, and 35-qubit chains after readout correction. The vertical
    axis uses a logarithmic scale.}
    \label{fig:local-gauss-check}
\end{figure}

We first quantify the preservation of Gauss's law during the measured dynamics. The Gauss-law constraint in Eq.~\eqref{eq:Gausslaw} requires physical states to satisfy \(G_l=0\) at every matter site. The corresponding local projector is $P_l^{\mathrm{G}}=\delta_{G_l,0}$, yielding the local satisfaction probability
\begin{equation}
P_{\mathrm{local}}^{(l)}=\langle P_l^{\mathrm{G}}\rangle.
\end{equation}
For an interior group ordered as gauge--matter--gauge, the allowed configurations in the prepared sector are \(\ket{200}\), \(\ket{010}\), and \(\ket{002}\). Accordingly, the local satisfaction probability is obtained by summing the probabilities of these three configurations. We average over all interior groups along each chain to obtain \(P_{\mathrm{local}}\). Figure~\ref{fig:local-gauss-check} shows the resulting mean local violation probability $1-P_{\mathrm{local}}$. At late times, the mean local violation is approximately $10$--$15\%$. The many-body reconstruction below is conditioned on the global Gauss-law sector.

\begin{figure*}[htbp]
    \centering
    \includegraphics[width=1\linewidth]{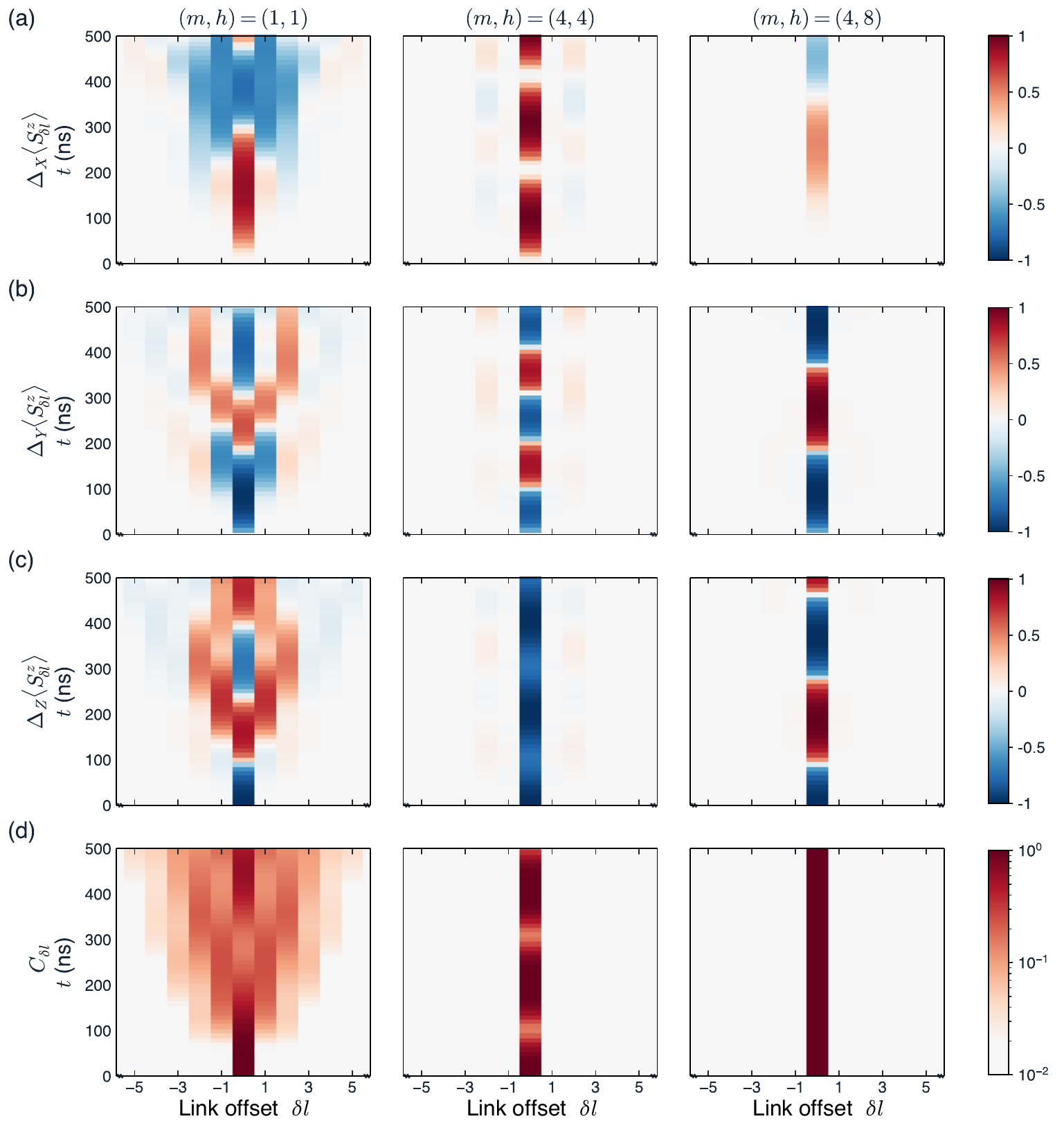}
    \caption{
    Local perturbation responses and squared commutators in a 35-site QLM.
    (a)--(c) Spatiotemporal profiles of the gauge-link spin
    responses $\Delta_X\langle \hat S_{\delta l}^z\rangle$,
    $\Delta_Y\langle \hat S_{\delta l}^z\rangle$, and
    $\Delta_Z\langle \hat S_{\delta l}^z\rangle$, respectively,
    for three different local information encodings.
    (d) Corresponding state-dependent squared commutator
    $C_{\delta l}$ evaluated in the false-vacuum state.
    The three columns correspond to
    $(m,h)=(1,1)$, $(4,4)$, and $(4,8)~\mathrm{MHz}$,
    representing the deconfined, confined, and resonantly
    confined regimes, respectively. Only the eleven bulk links around the central perturbation are shown for visual clarity.}
    \label{fig:local-response}
\end{figure*}

For the many-body reconstruction, we restrict the physical configurations to the Gauss-law sector \(\mathcal{G}\) selected by the initial state, in which all local Gauss-law constraints are simultaneously satisfied. The corresponding global projector is
\begin{equation}
P_{\mathrm{G}}=\prod_l P_l^{\mathrm{G}},
\end{equation}
with the boundary conditions fixed by the prepared sector. Since readout errors can produce observed strings outside this sector, we account for them using a calibrated readout likelihood.

For the 35-qubit reconstruction, we convert the single-shot IQ records into binary readout strings using the two reference states described in Sec.~\ref{sec:state2}. We encode the physical occupation \(n_i\) using a binary variable \(x_i\in\{0,1\}\), such that
\begin{equation}
n_i=\eta_i x_i,\qquad
\eta_i=
\begin{cases}
1, & i\in\text{matter sites},\\
2, & i\in\text{gauge links}.
\end{cases}
\end{equation}
Thus, the binary encoding distinguishes zero from nonzero occupation, while accounting for the different physical occupation numbers on matter sites and gauge links.

Assuming independent readout errors across qubits, the conditional readout likelihood is
\begin{equation}
\label{eq:joint-readout-likelihood}
\begin{aligned}
&R(\mathbf{y}\mid\mathbf{x})
=\prod_{i=1}^{35}
[\mathbf{R}_{i}]_{y_i,x_i},\\
&\mathbf{R}_{i}=
\begin{pmatrix}
F_{0,i} & 1-F_{1,i}\\
1-F_{0,i} & F_{1,i}
\end{pmatrix}.
\end{aligned}
\end{equation}
Here, $x$ and $y$ denote the true and observed binary configurations, respectively, and $[R_i]_{y_i,x_i}$ is the probability of observing $y_i$ given $x_i$.

For each distinct observed string in each run, we retain the \(K=512\) physical configurations with the largest readout likelihood, together with the prepared configuration. The union of these candidates defines a common support \(S_t\) at each evolution time. At each evolution time, we fit a common set of configuration weights across all runs by maximizing a truncated-likelihood objective. For each observed string, the objective includes the retained physical candidate configurations and the background contribution. An additional background component with a fixed readout distribution, corresponding to an independent equal mixture of the two possible true binary states on each qubit, is included in the fit. The configuration weights and background weight are optimized using expectation maximization (EM), with each observed string weighted by its shot count.

The site-resolved probability of nonzero occupation is obtained from the reconstructed distribution conditioned on the Gauss-law sector:
\begin{equation}
\label{eq:gauss-mle-site-population}
P_{\mathrm{nz},i}(t)
=
\sum_{\mathbf{x}\in S_t}
\frac{p_{t,\mathbf{x}}}{1-p_{t,\mathrm{bg}}}
\,\mathbf{1}(x_i=1),
\end{equation}
where \(p_{t,\mathbf{x}}\) and \(p_{t,\mathrm{bg}}\) are the fitted configuration and background weights, respectively, and \(\mathbf{1}(x_i=1)\) indicates nonzero occupation.

We estimate statistical uncertainties using a nonparametric bootstrap of the single-shot measurement data. For each run and evolution time, we independently resample the observed strings with replacement, keeping the total number of shots fixed. The candidate configurations and readout calibration are kept fixed across bootstrap realizations, since resampling changes the observed counts but does not introduce new observed strings. For each realization, we independently initialize and repeat the EM optimization using the resampled shot counts, and recompute the observables from the resulting reconstructed distribution.

We perform 200 bootstrap realizations and estimate the statistical uncertainties from the resulting distributions. All error bars shown in the main text are obtained from these bootstrap realizations. They represent the statistical spread of the reconstructed observables due to finite measurement statistics, conditional on the fixed readout calibration and selected candidate configurations.

\section{\label{sec:local-response}Local perturbation responses and squared commutators}
In the main text, local information is encoded in two
distinct configurations, namely the false-vacuum state
$|\mathrm{FV}\rangle$ and the locally perturbed state
$|\mathrm{Defect}\rangle=T_c|\mathrm{FV}\rangle$.
Here, we numerically extend this analysis to information
encoded in coherent superpositions of these two states.
Specifically, we consider three pairs of orthogonal
input states,
\begin{equation}
\begin{aligned}
|\pm X\rangle &= \frac{1}{\sqrt{2}}
\left(|\mathrm{Defect}\rangle
\pm|\mathrm{FV}\rangle\right),\\
|\pm Y\rangle &= \frac{1}{\sqrt{2}}
\left(|\mathrm{Defect}\rangle
\pm i|\mathrm{FV}\rangle\right),\\
|+Z\rangle &= |\mathrm{Defect}\rangle,\quad
|-Z\rangle = |\mathrm{FV}\rangle.
\end{aligned}
\end{equation}
The propagation of locally encoded information is probed
by the distinguishability of the evolved states through
local gauge-link spin measurements at link offset $\delta l=l-c$.
The corresponding response is defined as
\begin{equation}
\Delta_\alpha\langle S_{\delta l}^z\rangle(t)
=
\langle S_{l,l+1}^z(t)\rangle_{+\alpha}
-
\langle S_{l,l+1}^z(t)\rangle_{-\alpha}
\quad \alpha=X,Y,Z.
\end{equation}
For $\alpha=Z$, this reduces to the local perturbation
response $\Delta S_{\delta l}^z(t)$ defined in the main text.
While $\Delta_Z\langle S_{\delta l}^z\rangle$ probes information
encoded in distinct local configurations,
$\Delta_X\langle S_{\delta l}^z\rangle$ and
$\Delta_Y\langle S_{\delta l}^z\rangle$ probe information
encoded in the relative phases of their coherent superpositions.

To establish a connection between these responses and
operator spreading, we consider the state-dependent
squared commutator
\begin{equation}
C_{\delta l}(t)=
\left\langle
[T_c,S_{l,l+1}^z(t)]^\dagger
[T_c,S_{l,l+1}^z(t)]
\right\rangle_{\mathrm{FV}},
\end{equation}
which characterizes the growth of noncommutativity
between the local flip operator $T_c$ and the
time-evolved gauge-link spin operator $S_{l,l+1}^z(t)$.
Physically, it measures how the influence of the local flip spreads
to different gauge links, with a nonzero value
indicating that the evolved gauge-link spin observable
becomes sensitive to the local flip.

Using $T_c^2|\mathrm{FV}\rangle=|\mathrm{FV}\rangle$,
the response measured in the main text can be expressed
as a double commutator,
\begin{equation}
\Delta_Z\langle S_{\delta l}^z\rangle(t)
=
-\frac{1}{2}
\left\langle
[T_c,[T_c,S_{l,l+1}^z(t)]]
\right\rangle_{\mathrm{FV}}.
\end{equation}
By the Cauchy--Schwarz inequality, one readily obtains
\begin{equation}
\left|\Delta_Z\langle S_{\delta l}^z\rangle(t)\right|^2
\leq C_{\delta l}(t).
\end{equation}
A tighter bound can be obtained by projecting
$[T_c,S_{\delta l}^z(t)]|\mathrm{FV}\rangle$ onto the
two-dimensional encoding subspace spanned by
$|\mathrm{FV}\rangle$ and $|\mathrm{Defect}\rangle$,
yielding
\begin{equation}
\label{eq:response-bound}
\left|\Delta_Z\langle S_{\delta l}^z\rangle(t)\right|^2
+
\left|\Delta_Y\langle S_{\delta l}^z\rangle(t)\right|^2
\leq C_j(t).
\end{equation}
Since $T_c$ acts as the Pauli-$X$ operator within the
encoding subspace, the $X$ component of the projected
electric-field operator commutes with $T_c$.
Consequently, the above bound involves only the $Y$-
and $Z$-encoded responses, while the $X$-encoded response
provides a complementary probe of the dynamics.

Figure~\ref{fig:local-response} shows the numerical
results for the three representative parameter sets
considered in the main text.
All three responses exhibit pronounced light-cone-like
spreading in the deconfined regime, whereas their
spatial spreading is strongly suppressed in both the
confined and resonantly confined regimes.
These results indicate that the suppression of
information spreading is not limited to information
encoded in distinct local configurations but also
extends to information encoded in their coherences.
The squared commutator exhibits similar spatial
behavior, further supporting the suppression of
operator spreading in the false-vacuum background.